\documentclass{aa}  

\usepackage{textcomp}
\usepackage{graphicx}
\usepackage{txfonts}
\usepackage{lipsum}
\usepackage{natbib}
\bibpunct{(}{)}{;}{a}{}{,}
\usepackage[]{hyperref}
\hypersetup{colorlinks,citecolor=blue, linkcolor=blue, urlcolor=blue, breaklinks=true}
\usepackage{subcaption}
\usepackage{csquotes}
\usepackage{lscape}
\usepackage{placeins}

\begin{document}

   \title{\texttt{PILOT}: Physically-Informed Line identificatiOn Tool}

   \subtitle{A physically motivated classifier for metal lines in quasar spectra}

   \author{Francesco~Pistis\inst{\ref{unimib}, \ref{ncbj}, \ref{inaf_bologna}}\thanks{Corresponding author: francesco.pistis@unimib.it}
            \and Michele~Fumagalli\inst{\ref{unimib}, \ref{inaf_trieste}}
            \and Matteo~Fossati\inst{\ref{unimib}, \ref{inaf_brera}}
            \and Elena~S.~Mangola\inst{\ref{marseille}, \ref{unimib}}
            \and Trystyn~Berg\inst{\ref{unimib}, \ref{camosun}}
            \and Rajeshwari Dutta\inst{\ref{iucaa}}
            \and Ignasi~P\'{e}rez-R\'{a}fols\inst{\ref{pol_barc}}
            \and Matthew~Pieri\inst{\ref{marseille}}
            \and Margherita~Grespan\inst{\ref{oxford}, \ref{ncbj}}
            \and Luke~R.~Holden\inst{\ref{hertfordshire}}
            \and Angela~Iovino\inst{\ref{inaf_brera}}
            \and Katarzyna~Ma\l{}ek\inst{\ref{ncbj}}
            \and William~J.~Pearson\inst{\ref{ncbj}}
            \and Daniela~Vergani\inst{\ref{inaf_bologna}}
            \and Emanuel~Gafton\inst{\ref{ing}}
          }

   \institute{
                Dipartimento di Fisica \enquote*{G. Occhialini}, Universit\`{a} degli Studi di Milano-Bicocca, Piazza della Scienza 3, I-20126 Milano, Italy\label{unimib}
                \and 
                National Centre for Nuclear Research, ul. Pasteura 7, 02-093 Warsaw, Poland\label{ncbj}
                \and
                INAF - Osservatorio di Astrofisica e Scienza dello Spazio di Bologna, Via Piero Gobetti 93/3, I-40129 Bologna, Italy\label{inaf_bologna}
                \and
                INAF - Osservatorio Astronomico di Trieste, via G.B. Tiepolo 11, I-34143 Trieste, Italy\label{inaf_trieste}
                \and
                INAF - Osservatorio Astronomico di Brera, Via Brera 28, 20122 Milano, via E. Bianchi 46, 23807 Merate, Italy\label{inaf_brera}
                \and
                Aix Marseille Univ. CNRS, CNES, LAM, Marseille, France\label{marseille}
                \and
                Department of Physics and Astronomy Camosun College, 3100 Foul Bay Rd, Victoria, B.C., Canada, V8P 5J2\label{camosun}
                \and
                IUCAA, Postbag 4, Ganeshkind, Pune 411007, India\label{iucaa}
                \and
                Departament de F\'{i}sica, EEBE, Universitat Polit\'{e}cnica de Catalunya, c/Eduard Maristany 10, 08930 Barcelona, Spain\label{pol_barc}
                \and 
                Sub-department of Astrophysics, University of Oxford, Denys Wilkinson Building, Keble Road, Oxford OX1 3RH, UK\label{oxford}
                \and
                Centre for Astrophysics Research, University of Hertfordshire, Hatfield, AL10 9AB, United Kingdom\label{hertfordshire}
                \and
                Isaac Newton Group of Telescopes, Apartado 321, 38700 Santa Cruz de la Palma, Tenerife, Spain\label{ing}
              }

   \date{Received Month day, 2025}

  \abstract
   {Large spectroscopic surveys including quasar detections provide a powerful means to study the metal enrichment and physical properties of the intergalactic and circumgalactic medium through absorption-line systems. However, the automatic and reliable classification of metal absorption lines in the vast datasets produced by modern surveys remains a major challenge.}
   {We aim to develop a physically motivated, automated, and scalable method for the classification of metal absorption lines in quasar spectra, suitable for application to current and forthcoming wide-field spectroscopic surveys such as WEAVE and the currently active DESI.} 
   {We present a rule-based classification algorithm that exploits the physical wavelength separations of atomic transitions within a given ion, together with curve-of-growth limits on their equivalent-width ratios.  
The method operates on the output of continuum fitting and line-detection algorithms and identifies absorption systems by matching multiplets within a velocity tolerance.  
The pipeline is developed and validated using a large set of realistic WEAVE-like mock spectra, and subsequently applied to DESI DR1 quasar observations.  
Completeness and purity are quantified on the mocks using confusion matrices and, for DESI, by injecting mock absorbers into the observed spectra; the physical validity of the classification is assessed through measurements of the \ion{C}{iv} equivalent-width distribution function.}
   {On mock spectra, \texttt{PILOT} recovers ${\sim80\%}$ of the detected lines of the strong transitions of \ion{C}{iv}, \ion{Mg}{ii}, \ion{Fe}{ii}, and \ion{Si}{iv} (up to ${90\%}$ at ${\mathrm{S}/\mathrm{N}_\mathrm{line} > 7}$), with a purity above ${90\%}$.
The dominant limitation arises from the detection of low signal-to-noise (${\mathrm{S}/\mathrm{N}_\mathrm{line} < 4}$) absorption features rather than from the classification stage itself.
Applied to DESI DR1, the pipeline identifies about ${2\times10^5}$ \ion{C}{iv}${\lambda1548}$ absorbers at ${2.1 < z_\mathrm{abs} < 3.8}$.
Their completeness- and purity-corrected equivalent-width distribution function agrees with SDSS, Keck/HIRES, and VLT/UVES measurements, with a median tension of ${0.8}$--${1.4\,\sigma}$ above their completeness limits. It is higher than a previous DESI-based measurement (median tension of ${2.6}$--${2.7\,\sigma}$ above its completeness limit), mainly at low equivalent widths, where the Schechter and exponential functional forms adopted diverge, and is consistent with it within the uncertainties at ${W_\mathrm{r} \geq 1}$~\AA.}
   {The proposed \texttt{PILOT} provides an accurate, interpretable, and computationally efficient solution for metal-line identification in large quasar spectroscopic datasets.  
It is well-suited for next-generation surveys and enables the construction of large, homogeneous absorber catalogs for statistical studies of the metal enrichment and baryon cycle in the Universe.}


   \maketitle
   \nolinenumbers

\section{Introduction}\label{sec:intro}

Quasar absorption lines provide a powerful diagnostic of the physical conditions, chemical enrichment, and kinematics of the intergalactic and circumgalactic medium (IGM and CGM, respectively).  
In particular, the Ly${\alpha}$ forest traces the large-scale distribution of baryons and serves as a sensitive probe of cosmological parameters and structure formation \citep[e.g.,][]{rachi1998lya, mcdonald2006lyalpha, walther2019lya, gaikwad2021lya}.  
In addition to hydrogen absorption, metal-line systems such as \ion{C}{iv}, \ion{Si}{iv}, and \ion{Mg}{ii} reveal the processes of gas accretion, outflows, and feedback around galaxies \citep[e.g.,][]{churchill2003voigt, turner2014metal, lehner2019metal, dutta2020magg, dodorico2022siiv, galbiati2023magg}.  
The balance between inflows and outflows, the so-called ``cosmic baryon cycle'', between galaxies and their CGM is at the core of galaxy formation and evolution studies, and it is required to gain a full view of how galaxies form and evolve.

The metals produced inside stars are ejected into the interstellar medium (ISM) through feedback mechanisms
driven by stellar winds, supernovae, and active galactic nuclei (AGNs) \citep[e.g.,][]{keres2005gas, somerville2015evo, peroux2020metal, fumagalli2024cgm}.
These metals supplement the IGM and CGM, creating a reservoir from which galaxies can gradually re-accrete cold gas over time \citep[e.g.,][]{dave2010accretion, angles2017bcycle, nelson2020cgm}. 
In turn, this cyclical exchange of gas and metals is crucial for galaxy evolution \citep[e.g.,][]{oppenheimer2008feed, muratov2017metal}. 
Therefore, it is essential to trace the distribution and evolution of metals within the ISM, CGM, and IGM to fully understand the metal and baryon cycles that shape galaxy evolution. 
Consequently, identifying and characterizing these absorption features in large spectroscopic datasets is instrumental to the progress of modern extragalactic astrophysics.

Over the past two decades, wide-field spectroscopic surveys have produced vast samples of quasar spectra, enabling statistical analyses of absorption systems on unprecedented scales \citep[e.g.,][]{paris2017dr12, lyke2020dr16sdss, desi2026dr1}.
The baryon cycle was studied with the Sloan Digital Sky Survey \citep[SDSS,][]{abazajian2009sdss, alam2015dr12, lyke2020dr16sdss, anand2021qsoabs} within the Extended Baryon Oscillation Spectroscopic Survey \citep[eBOSS,][]{lan2018cgm, mukae2020eboss, yang2022metal}, it is being studied by the Dark Energy Spectroscopic Instrument \citep[DESI,][]{anand2025civ, napolitano2025mgii}, and will be studied by the 4-metre Multi-Object Spectroscopic Telescope \citep[4MOST,][]{peroux2023bycycle, szakacs2023mgii}.
The forthcoming WHT Enhanced Area Velocity Explorer (WEAVE) survey \citep{dalton2016weave, jin2024weave} will further expand this domain, delivering hundreds of thousands of quasar spectra at resolving powers of ${R \simeq 5000}$ and ${R \simeq 20000}$ across thousands of square degrees.  
However, the automatic and reliable classification of absorption lines in such large datasets remains a challenging task due to the diversity of spectral features, noise properties, and line blending effects.

Traditional approaches to absorption-line identification rely on matched filtering \citep[e.g.,][]{raghunathan2016mgii, anand2021qsoabs, lee2021mgii, lan2026desi} or template cross-correlation \citep[e.g.,][]{lofthouse2020muse} for either strong \ion{H}{i} absorbers \citep[e.g.,  Lyman limit systems;][]{prochaska2009baryons, prochaska2013qpq} or strong metal transitions \citep[e.g.,][]{cooksey2012civ, cooksey2013civ, simcoe2006civ, simcoe2011civ, zhu2013mgii}.
While effective in controlled settings, these methods have typically required human supervision, or human pre-processing in the form of continuum-fitting and/or exclusion of spectral regions affected by instrumental systematics.  
The increasing data volume and spectral complexity of next-generation surveys motivate the development of new algorithms capable of robust, automated, and scalable classification of absorption features \citep[e.g.,][]{zhao2019mgii, xia2022caii, szakacs2023mgii, anand2025civ, napolitano2025mgii}.

In this work, we present a new algorithm designed to classify absorption lines in quasar spectra with high accuracy and computational efficiency. 
The method exploits the physical wavelength separation of different transitions of a given ion, together with the equivalent-width ratios allowed by the curve of growth. 
We validate the algorithm using a library of synthetic quasar spectra constructed to reproduce the characteristics of WEAVE observations, including instrumental resolution and realistic noise.  
The performance of the algorithm is quantified in terms of completeness, purity, and classification mixtures. Finally, we deploy this classification method on the DESI DR1 data and confirm that the recovered statistics for \ion{C}{iv} absorption match the literature results.  

This paper is organized as follows.  
Section~\ref{sec:data} describes the simulated datasets together with the spectral models employed (WEAVE-like mock data, Sect.~\ref{subsec:weave}), and the DESI data used to test the methodology (Sect.~\ref{subsec:desi}).  
Section~\ref{sec:method} introduces the algorithm and its implementation.  
Section~\ref{sec:class} presents the performance evaluation and tests on mock data.
Section~\ref{sec:desi} shows the test of the methodology on DESI observations.
Section~\ref{sec:disc} discusses the performance with respect to other works,
and Sect.~\ref{sec:concl} summarizes the main results and outlines future applications to forthcoming WEAVE-QSO (WQ) observations.
For a fair comparison with the results in the literature, we adopted both the cosmology from the Wilkinson Microwave Anisotropy Probe \citep[WMAP,][]{wmap2013final} and from Planck \citep{planck2016planck} results.

\section{Data}\label{sec:data}

This work exploits two datasets with different purposes.
WEAVE-like mock data (see Sect.~\ref{subsec:weave}) are used for the development of the pipeline, including the training of the neural network (NN) models used for pre-processing the data, and the optimization of \texttt{PILOT} (see Sect.~\ref{sec:method} and Sect.~\ref{sec:class}).
DESI observations (see Sect.~\ref{subsec:desi}) are used as a test of the performance of the pipeline on data that were not used during the development of the pipeline itself (see Sect.~\ref{sec:desi}).

\subsection{WEAVE-like mock data}\label{subsec:weave}
WEAVE is a next-generation wide-field spectroscopic facility installed on the ${4.2}$-m William Herschel Telescope (WHT) at the Observatorio del Roque de los Muchachos, La Palma, Spain \citep{dalton2012weave, dalton2016weave}.
The instrument provides a ${2}$~deg field of view equipped with a fiber positioner capable of allocating up to ${1000}$ fibers simultaneously, covering the wavelength range of ${3660}$--${9590}$ \AA.
The principal scientific goals of the WEAVE surveys include tracing the formation and evolution of galaxies and stellar populations across a wide range of environments over the past ${5}$--${8}$~Gyr, as well as constraining the evolution of the cosmic distance scale \citep{jin2024weave}.

In addition, the WEAVE-QSO (WQ) survey aims to obtain spectra for up to ${450\,000}$ quasars at high redshift over a maximum area of ${\sim10\,000~\mathrm{deg}^2}$ \citep[WQ-Wide;][]{jin2024weave}.
Targets are selected to have quasar redshift ${z_\mathrm{QSO} > 2.2}$, ensuring coverage of the Ly${\alpha}$ forest at ${z > 2}$.

This work is based on a library of ${\approx180\,000}$ synthetic quasar WEAVE-like spectra.
These spectra were generated by drawing random continuum shapes from principal components derived from high-quality BOSS spectra \citep{paris2011pca, paris2012dr9, paris2014dr10, paris2017dr12, paris2018dr14}.
A model of the Ly${\alpha}$ forest, based on skewers extracted from hydrodynamical simulations \citep{bolton2017sherwood}, was incorporated, together with intervening metal absorption systems associated with quasars.
The frequency and redshift distributions of these absorbers were tuned to reproduce the observed statistics \citep{paris2018dr14, shu2019agngaia, lyke2020dr16sdss}.
The mock spectra were resampled and convolved with a line-spread function to reproduce the WEAVE resolving powers, ${R \simeq 5000}$ and ${R \simeq 20\,000}$, corresponding to the low- and high-resolution observing modes, respectively, and covering the wavelength range ${366}$--${959\ \mathrm{nm}}$ \citep{jin2023weave}. 
Flux-dependent noise was added to mimic WEAVE-like observing conditions, assuming an airmass of ${a = 1.107}$ and a sky surface brightness of ${b_\mathrm{sky} = 20.92\ \mathrm{mag}\,\mathrm{arcsec^{-2}}}$, which reflects well the typical observing conditions expected for the WQ survey.

The simulated absorbers were generated using the WEAVE mock-generation framework by first sampling \ion{H}{i} absorbers from the empirical column density distribution function, ${f(N_{\mathrm{\ion{H}{i}}},z)}$, over the adopted ranges in \ion{H}{i} column density (${17 \leq \log N_{\mathrm{\ion{H}{i}}} / \mathrm{cm^{-2}} \leq 22.5}$) and redshift (${0.2 \leq z \leq 5.8}$). 
For each simulated sightline, absorbers were randomly assigned according to the expected incidence in each (${N_{\mathrm{\ion{H}{i}}},z}$) bin. 
Systems were classified as Lyman Limit Systems (LLSs), sub-damped Ly${\alpha}$ absorbers (sub-DLAs), or damped Ly${\alpha}$ absorbers (DLAs) based on their \ion{H}{i} column density, and metal column densities were assigned by sampling observed absorbers with similar ${N_{\mathrm{\ion{H}{i}}}}$ and redshift from an empirical absorber catalog \citep{rafelski2012chemdla, fumagalli2017hafluo, berg2015chemdla, berg2016chemdla, berg2021chemsubdla}. 
Where measurements were unavailable (primarily for LLSs), metal column densities were estimated using an assumed metallicity distribution and ionization corrections. 
The resulting column densities were used to generate physically consistent absorption profiles for all transitions of each ion listed in the adopted atomic line list. 
Line profiles, intrinsic widths, and equivalent widths (EWs) were computed self-consistently by the NMF Profile Maker \citep[\texttt{NMF-PM},][]{longobardi2023codes}, which uses a non-negative matrix factorization (NMF) to model the absorption profiles from the assigned column density and atomic parameters (oscillator strengths and rest wavelengths). 
Consequently, the EW and doublet-ratio distributions emerge naturally from the underlying column-density distribution and the transition physics, including saturation effects. 
The synthetic absorption profiles were generated on an oversampled wavelength grid and inserted multiplicatively into an initially flat continuum, so that overlapping absorbers combine through the addition of their optical depths. 
The resulting high-resolution spectra were subsequently convolved with the WEAVE instrumental line-spread function and resampled onto the WEAVE wavelength grid to produce the final mock spectra used for training and evaluation.

\begin{table}
\centering
\caption{Metal ion names and rest wavelengths for transitions inserted in the mock spectra.}
\label{tab:metal_ions}
\begin{tabular*}{\columnwidth}{l @{\extracolsep{\fill}} l l }
\hline\hline
Ion name & Rest-frame ${\lambda_\mathrm{RF}}$ (\AA) & Rest-frame ${\lambda_\mathrm{RF}}$ (\AA)\\
    & detected & undetected\\
\hline
\noalign{\smallskip}
${\ion{Al}{ii}}$& ${1670}$ & \\
\hline
\noalign{\smallskip}
${\ion{Al}{iii}}$&  & ${1854}$, ${1857}$, ${1862}$\\
\hline
\noalign{\smallskip}
${\ion{C}{i}}$ &  & ${1328}$, ${1560}$, ${1656}$\\
\hline
\noalign{\smallskip}
${\ion{C}{ii}}$ & ${1334}$ & \\
\hline
\noalign{\smallskip}
${\ion{C}{iv}}$  & ${1548}$, ${1550}$ & \\
\hline
\noalign{\smallskip}
${\ion{Cr}{ii}}$  &  & ${2056}$, ${2062}$, ${2066}$\\
\hline
\noalign{\smallskip}
${\ion{Fe}{ii}}$ & ${1608}$, ${2382}$, ${2600}$ & ${1611}$, ${2344}$, ${2374}$, ${2586}$\\
\hline
\noalign{\smallskip}
${\ion{Mg}{ii}}$ & ${2796}$, ${2803}$ & \\
\hline
\noalign{\smallskip}
${\ion{Mn}{ii}}$ & ${2576}$, ${2594}$ & \\
\hline
\noalign{\smallskip}
${\ion{Ni}{ii}}$ & ${1709}$, ${1741}$ & ${1317}$, ${1370}$, ${1454}$, ${1751}$\\
\hline
\noalign{\smallskip}
${\ion{O}{i}}$  & ${1302}$ & \\
\hline
\noalign{\smallskip}
${\ion{S}{ii}}$ & ${1250}$, ${1253}$, ${1259}$ & \\
\hline
\noalign{\smallskip}
${\ion{Si}{ii}}$ & ${1260}$, ${1304}$, ${1526}$, ${1808}$ & \\
\hline
\noalign{\smallskip}
${\ion{Si}{iv}}$ & ${1393}$, ${1402}$ & \\
\hline
\noalign{\smallskip}
${\ion{Zn}{ii}}$ & ${2026}$ & ${2062}$\\
\hline
\end{tabular*}
\tablefoot{The last column marks whether transitions are visible in the redshift range of the WEAVE observation and, at the same time, pass the detectability selection ${\mathrm{S}/\mathrm{N}_\mathrm{line} > 1.5}$.}
\end{table}

\begin{figure}
    \centering
    \resizebox{\hsize}{!}{\includegraphics{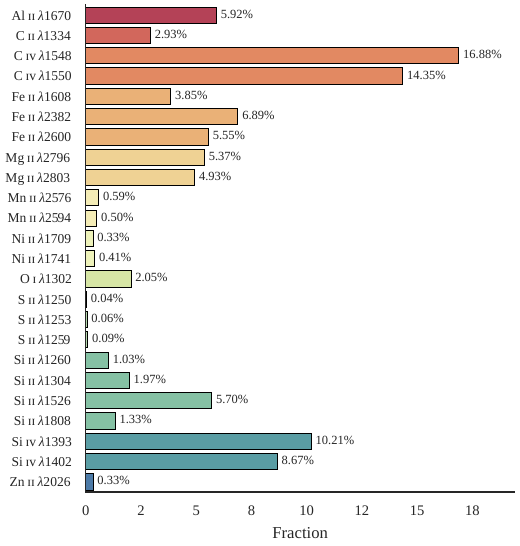}}
    \caption{Histogram of transition classes analyzed. Zero-count classes that did not pass the selection on redshift or ${\mathrm{S}/\mathrm{N}_\mathrm{line} > 1.5}$ are excluded from the histogram. The histogram reports the percentage fraction of the total sample of detected (line ${\mathrm{S}/\mathrm{N} > 1.5}$) lines.}
    \label{fig:ion_transition}
\end{figure}

These mock spectra have been updated from previous works \citep{pistis2025continuum, mangola2026unet}.
First, atmospheric sky emission features are now included in the simulated spectra \citep[as done in][]{mangola2026unet}. 
Second, the list of injected metal lines was updated and extended, with 15 ion classes totaling 42 unique transitions.
Table~\ref{tab:metal_ions} shows the metal ions and the corresponding transitions included in the mocks, and Fig.~\ref{fig:ion_transition} shows the histogram of the metal transitions injected in the spectra with the catalog fraction for each transition.
In this work, we used only lines that are potentially detectable given the typical quality of WEAVE-like spectra of quasars with ${r}$-band magnitude ${m_r < 21}$~mag. 
For this selection, we used a threshold of ${\mathrm{S}/\mathrm{N}_\mathrm{line} > 1.5}$, where ${\mathrm{S}/\mathrm{N}_\mathrm{line}}$ is defined as
\begin{equation}
    \mathrm{S}/\mathrm{N}_\mathrm{line} \equiv W_\mathrm{r} / \sigma_{W_\mathrm{r},\mathrm{noise}}.
\label{eq:snr_line}
\end{equation}
The EW and its associated error are computed following the derivation in \cite{vollmann2006ew}, assuming that the continuum does not have an error and discretizing over the pixel values to obtain 
\begin{equation}
    W_\mathrm{r} = \Delta\lambda\displaystyle\sum_{i = \mathrm{px}_i}^{\mathrm{px}_f} \left( 1-f_i \right) \quad \sigma_{W_\mathrm{r},\mathrm{noise}} = \Delta\lambda\sqrt{\displaystyle\sum_{i = \mathrm{px}_i}^{\mathrm{px}_f}\sigma_{f,i}^2},
\label{eq:snr}
\end{equation}
where ${f}$ is the continuum normalized flux, ${\sigma_f}$ is the error associated with the flux, ${\Delta\lambda}$ is the bin spacing of the wavelength array, and ${\mathrm{px}_{i,f}}$ are the initial and final spectral bins of the line.
In the case of multiplets, both the computation of the ${\mathrm{S}/\mathrm{N}_\mathrm{line}}$ and the detection selection are applied to each transition separately.
This ${\mathrm{S}/\mathrm{N}_\mathrm{line}}$ threshold has been chosen to be the minimal ${\mathrm{S}/\mathrm{N}_\mathrm{line}}$ of lines to be included in absorption line catalogs, given the characteristics of the spectrograph used in WEAVE.
The final sample of ions and transitions produces a very unbalanced absorption catalog.
Details on the detectability of various transitions within our mock spectra are provided in Table~\ref{tab:metal_ions}.

\subsection{DESI}\label{subsec:desi}

For testing the pipeline on real data, we used the first public data release of DESI\footnote{\url{https://data.desi.lbl.gov/doc/releases/dr1/}} \citep[DESI DR1,][]{desi2025dr1}, which includes ${1\,553\,713}$ quasar spectra with wavelength coverage within ${3600\ \AA}$--${9680\ \AA}$ and a resolution of ${R = 2000}$ at the bluest edge and ${R = 5500}$ at the reddest edge of the spectra. The complete catalog of quasars covers the redshift range ${\left[ 0.2, 4.0 \right]}$.

Since the WEAVE-like mock sample does not include broad absorption line (BAL) spectra, we analyzed DESI DR1 with the public \texttt{baltools}\footnote{\url{https://github.com/paulmartini/baltools}} software to calculate BAL information \citep{filbert2023baldesi, martin2025bal}.
The software estimates the quasar continuum using the eigenvectors of principal component analysis \citep[PCA,][]{brodzeller2023desipca} and computes the absorption index for \ion{C}{iv} defined as:
\begin{equation}
    \mathrm{AI}_\ion{C}{iv} = -\int^{0}_{25\,000} \left[ 1 - \frac{f(v)}{0.9} \right] C(v) dv,
\end{equation}
where ${f(v)}$ is the observed flux of the quasar divided by a quasar model if the BAL features were not present, ${C(v)}$ is a function that is zero unless the term ${\left[ 1 - \frac{f(v)}{0.9} \right]}$ is greater than zero for more than ${450\ \mathrm{km/s}}$, in which case it is set equal to one, and the integral goes from ${0\ \mathrm{km/s}}$ to ${25\,000\ \mathrm{km/s}}$ blueward of the \ion{C}{iv} emission line.

Starting from a sample of ${1.5 \times 10^6}$ quasar spectra of the DESI DR1, we selected sources with a redshift ${2.5 < z < 3.9}$ (${10.9\%}$ of the full sample), a PCA ${\chi^2_\mathrm{red} < 10}$ from \texttt{baltools} (${10.7\%}$ of the full sample and ${98\%}$ retained from the previous selection) in order to have a good continuum fit while looking for BALs, and finally keeping non-BALs with ${\mathrm{AI} = 0}$ (${8.3\%}$ of the full sample and ${77.3\%}$ retained from the previous selection) for a final sample of ${129\,601}$ quasar spectra. See Appendix~\ref{app:sel} for the selection effects on the redshift, ${r}$-magnitude, and median ${\mathrm{S}/\mathrm{N}}$ per pixel distributions.

We then run the absorption line identification NN models presented in \citet{mangola2026unet}. To this end, we resample the spectra to ${16\,384}$ pixels, uniformly sampling the rest-frame wavelength range ${1230\ \AA}$--${3095\ \AA}$.
This range is covered by quasars in the redshift range ${\left[ 2.5, 3.9 \right]}$.

\section{Methodology}\label{sec:method}

\begin{figure}
    \centering
    \resizebox{\hsize}{!}{\includegraphics{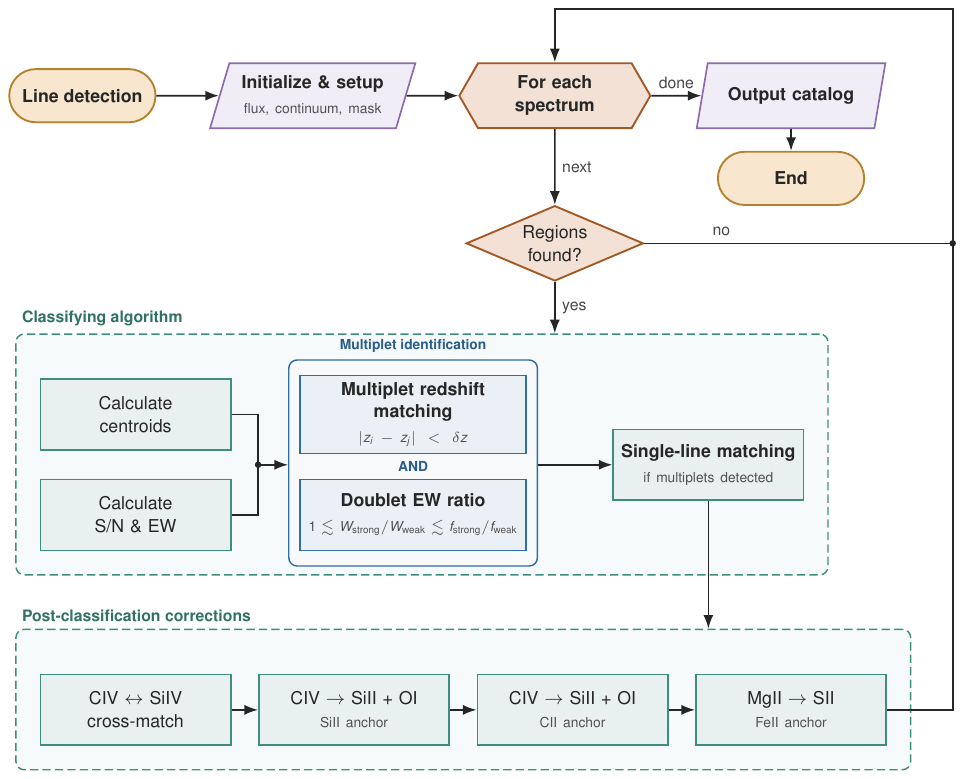}}
    \caption{Schematic view of the methodology of this work. The comprehensive details of each step in this flowchart are presented in Sect.~\ref{sec:method}.}
    \label{fig:flow}
\end{figure}

Our goal is the classification of absorption lines, which we achieve using only the physical concept of absorbing systems, i.e., the same system is observed either with different transitions of a given metal ion at the same redshift or with different metal ions at the same redshift.
The classifier is based on two physical concepts: i) the separation between transitions of a given ion, and ii) the interpretation of absorbing systems. A given intervening cloud will show different absorption lines according to its metallicity. Assuming we detect a gas cloud using the \ion{C}{iv} doublet, the same cloud can also produce absorption lines from other ions. Therefore, knowing the redshift of that cloud, we check if any other detected absorption can be classified as an ion/transition at that redshift. This includes not only single-transition ions, but also, for example, doublets where the weak transition was not detected.
Figure~\ref{fig:flow} summarizes the workflow of the algorithm.
As pre-processing steps, we apply the continuum fitting method presented in \citet{pistis2025continuum}. Continuum fitting is performed by an autoencoder that takes fluxes (each spectrum is normalized by the median flux at ${\lambda = 1450}$ \AA) and, for each spectrum, returns the continuum. On these products, we then run the line detection algorithms used in \citet{mangola2026unet}. Line detection is performed by a U-Net that takes continuum-normalized spectra as input and, for each spectrum, returns a binary mask that flags spectral pixels covered by absorption features. Then, we input the flux, the continuum, and the absorption mask into the \texttt{PILOT} algorithm.
\texttt{PILOT} calculates the centroids of the absorption by averaging the wavelength within the masked regions and weighting each pixel by the absorption value
\begin{equation}
    \lambda_\mathrm{obs} = \frac{\displaystyle\sum_{i = \mathrm{px}_i}^{\mathrm{px}_f} \lambda_i \left( 1 - f_i \right)}{\displaystyle\sum_{i = \mathrm{px}_i}^{\mathrm{px}_f} \left( 1 - f_i \right)}\:,
\end{equation}
where ${f}$ is the continuum-normalized flux, ${\lambda}$ the associated wavelength, and ${\mathrm{px}_{i,f}}$ are the initial and final bins of the detected lines. 

Using the line centroid in the observed frame, the algorithm computes the expected redshift of the whole set of possible transitions of a given ion for each observed wavelength. Specifically, for every absorption feature, a set of ${z_{\mathrm{Ion}, \mathrm{Transition}}}$ is computed cycling over all rest-frame wavelengths:
\begin{equation}
    z_{\mathrm{Ion}, \mathrm{Transition}} = \frac{\lambda_\mathrm{obs}}{\lambda_\mathrm{rest}} -1 .
\end{equation}
The ${z_{\mathrm{Ion}, \mathrm{Transition}}}$ values higher than the redshift of the quasar are rejected.
Among the valid redshift values, the algorithm looks for multiple lines that correspond to multiplets within a redshift/velocity tolerance and for which the measured EW ratio of the stronger (s) to the weaker (w) transition, ordered by ${f\lambda_\mathrm{rest}}$, lies between the optically thick (${W_{\mathrm{r},\mathrm{s}}/W_{\mathrm{r},\mathrm{w}} = \lambda_\mathrm{s}/\lambda_\mathrm{w}}$) and the optically thin (${W_{\mathrm{r},\mathrm{s}}/W_{\mathrm{r},\mathrm{w}} = f_\mathrm{s}\lambda_\mathrm{s}^2/f_\mathrm{w}\lambda_\mathrm{w}^2}$) limits of the curve of growth. A pair is rejected only if ${W_{\mathrm{r},\mathrm{s}} - r\,W_{\mathrm{r},\mathrm{w}}}$, with ${r}$ the limiting ratio, falls outside the limit by more than ${k\,\sigma}$ of this difference, where ${k}$, set to ${k=3}$ in this work, is a parameter that can be chosen. For \ion{C}{iv}, the two limits are ${W_{\mathrm{r},1548}/W_{\mathrm{r},1550} \simeq 1}$ and ${\simeq 2}$. The thin limit also rejects pairs of lines of different ions that mimic a doublet, such as \ion{O}{i}~${\lambda1302}$ and \ion{Si}{ii}~${\lambda1304}$, whose EW ratio is not bound by these limits.
If multiple solutions are found, the best ion class is chosen as the one with the highest score, ${\mathcal{S}_{z}}$, defined as
\begin{equation}
    \mathcal{S}_{z} = 1 - \frac{\Delta z}{z_\mathrm{tol}},
\end{equation}
where ${\Delta z}$ is the redshift difference between two transitions and ${z_\mathrm{tol}}$ is the redshift tolerance.
The score ${\mathcal{S}_{z}}$ has values within the range ${[0,1]}$.
The ${\mathcal{S}_{z}}$ is then multiplied by the term
\begin{equation}
    \mathcal{S}_{M} = \frac{N_\mathrm{obs}}{N_\mathrm{exp}},
\end{equation}
where ${N_\mathrm{obs}}$ is the number of observed transitions of a given multiplet and ${N_\mathrm{exp}}$ is the number of expected transitions from Table~\ref{tab:metal_ions}.
The score ${\mathcal{S}_{M}}$ has values within the range ${(0,1]}$.
This term favors complete multiplets or doublets over higher-order (i.e., higher number of transitions) but incomplete multiplets.
After classifying the multiplets, we obtain a set of absorbing systems and their corresponding redshifts.
Finally, the algorithm searches for other transitions, including metals with single transitions, that correspond to the redshifts of these systems.
This final step enables the identification of doublets for which the weaker transition is not detected because it is hidden by noise, by associating the detected stronger transition with absorbing systems identified from other metal lines.

After a first classification, the algorithm performs four corrections, each subject to the same EW-ratio check. First, if a \ion{C}{iv} doublet is detected, it is checked if other lines can be classified as \ion{Si}{iv} at the same redshift, and vice versa, forcing a reclassification. This is physically motivated by the fact that both ions are often found to coexist in ionized gas, and hence we can adopt a strong prior on the presence of \ion{Si}{iv} at the redshift of a known \ion{C}{iv} (and vice versa). For the second correction, if a \ion{C}{ii}~${\lambda1334}$ system and a \ion{C}{iv} system are found in the same spectrum, it is checked if the assumed \ion{C}{iv} can be reclassified as \ion{O}{i} ${\lambda 1302}$ for the assumed \ion{C}{iv} ${\lambda 1548}$ line, and as \ion{Si}{ii} ${\lambda 1304}$ for the assumed \ion{C}{iv} ${\lambda 1550}$, at the same redshift as the \ion{C}{ii} system. If this is possible, the algorithm reclassifies the initial \ion{C}{iv} doublet based on the prior that low ions are more likely to be present, given the low-ionization system already identified. 
The third correction is the same test, anchored instead on a \ion{Si}{ii} system identified from the ${\lambda1260}$, ${\lambda1526}$, or ${\lambda1808}$ transitions (excluding ${\lambda1304}$, which is the line under test).
Finally, a similar correction is applied when a \ion{Mg}{ii} doublet and \ion{Fe}{ii} transitions are found in the same spectrum, reducing the misclassification of the ``doublet'' \ion{S}{ii} ${\lambda 1253 + \mathrm{\ion{S}{ii}}\ \lambda 1259}$ as a \ion{Mg}{ii} doublet: lines classified as \ion{Mg}{ii} are reclassified as \ion{S}{ii} ${\lambda1250}$, ${\lambda1253}$, or ${\lambda1259}$ when they match the redshift of an \ion{Fe}{ii} system identified from the ${\lambda1608}$, ${\lambda2382}$, or ${\lambda2600}$ transitions.
The score value (${\mathcal{S} = \mathcal{S}_{z} \times \mathcal{S}_{M}}$) of a line reclassified by any of the corrections is set to ${-1}$.
After the corrections, a final pass re-checks the EW ratio of every pair of distinct transitions of each system of a given ion, since a system assembled from several matches can contain pairs that were not compared at an earlier stage; systems with any pair outside the limits are left unclassified.

Using the true centroids of the absorption lines in the mock sample, we tested different tolerance values for matching transitions, corresponding in the velocity space to ${50\ \mathrm{km}/\mathrm{s}}$, ${150\ \mathrm{km}/\mathrm{s}}$, ${250\ \mathrm{km}/\mathrm{s}}$, ${500\ \mathrm{km}/\mathrm{s}}$, and ${1000\ \mathrm{km}/\mathrm{s}}$.

The velocity tolerance, ${v_{\rm tol}}$, determines the maximum allowed redshift difference between two candidate transitions to be considered part of the same absorption system. To determine its optimal value, we evaluate the classification performance as a function of the tolerance by means of the confusion matrix.

For a multiclass classification problem with ${N_{\rm class}}$ classes, the confusion matrix is defined as
\begin{equation}
C_{ij},
\end{equation}
where ${i}$ denotes the true class and ${j}$ the predicted class. The diagonal elements, ${C_{ii}}$, correspond to correctly identified objects, while the off-diagonal elements represent misclassifications.
To avoid biases caused by the highly imbalanced distribution of ionic species and transitions, each row of the confusion matrix is normalized by the total number of objects belonging to the corresponding true class,
\begin{equation}
\tilde{C}_{ij}
=
\frac{C_{ij}}
{\sum_{k=1}^{N_{\rm class}} C_{ik}}.
\end{equation}
Consequently, every row sums to unity,
\begin{equation}
\sum_{j=1}^{N_{\rm class}} \tilde{C}_{ij}=1,
\end{equation}
and the diagonal element becomes
\begin{equation}
\tilde{C}_{ii}
=
\frac{C_{ii}}
{C_{ii}+{\rm FN}_i},
\end{equation}
which is simply the completeness of class ${i}$,
\begin{equation}\label{eq:completeness}
{\rm Completeness}_i
=
\frac{{\rm TP}_i}
{{\rm TP}_i+{\rm FN}_i},
\end{equation}
where ${{\rm TP}_i}$ and ${{\rm FN}_i}$ denote the true positives and false negatives of class ${i}$, respectively.

The trace of the normalized confusion matrix is therefore
\begin{equation}
{\rm Tr}(\tilde{C})
=
\sum_{i=1}^{N_{\rm class}}
\tilde{C}_{ii}
=
\sum_{i=1}^{N_{\rm class}}
{\rm Completeness}_i.
\end{equation}
To compare different tolerances independently of the number of classes, we normalize the trace,
\begin{equation}
\mathcal{S}(v_{\rm tol})
=
\frac{1}{N_{\rm class}}
{\rm Tr}(\tilde{C})
=
\frac{1}{N_{\rm class}}
\sum_{i=1}^{N_{\rm class}}
{\rm Completeness}_i,
\end{equation}
which corresponds to the macro-averaged recall (or balanced recall) over all classes.
The optimal velocity tolerance is then defined as
\begin{equation}
v_{\rm tol}^{\rm opt}
=
\arg\max_{v_{\rm tol}}
\mathcal{S}(v_{\rm tol}).
\end{equation}
Small values of ${v_{\rm tol}}$ tend to miss genuine associations between transitions, reducing the completeness of the recovered systems, whereas excessively large values increase the probability of spurious matches and class confusion. Maximizing the normalized trace therefore identifies the tolerance that yields the highest average completeness across all classes while minimizing incorrect associations.

\begin{figure}
    \centering
    \resizebox{\hsize}{!}{\includegraphics{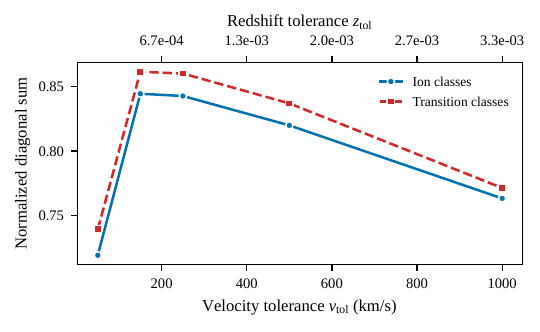}}
    \caption{Accuracy of \texttt{PILOT} (ion classes in blue and transition classes in red) as a function of the match tolerance values in velocity and redshift.}
    \label{fig:opt}
\end{figure}

Figure~\ref{fig:opt} shows the evaluation of the tolerance values.
For both ions and transitions, a peak (${\sim 84\%}$ and ${\sim 86\%}$ for ions and transitions, respectively) is found around ${150\ \mathrm{km}/\mathrm{s}}$--${250\ \mathrm{km}/\mathrm{s}}$.
For the following analysis, we set the tolerance to ${150\ \mathrm{km}/\mathrm{s}}$.

\section{Classification}\label{sec:class}

We evaluated the algorithm's performance for both ion and transition classes.
Absorption lines with a ${\mathrm{S}/\mathrm{N}_\mathrm{line} < 1.5}$ are considered not detected in the mock sample.
We focus on two metrics, completeness and purity. The former is defined by Eq.~\ref{eq:completeness}, while the latter is defined as
\begin{equation}
    \text{Purity} =\frac{\mathrm{TP}}{\mathrm{TP} + \mathrm{FP}}
\end{equation}
where TP is the count of true positives and FP is the count of false positives. In each mock spectrum, every detected line (the wavelength interval of its U-Net mask region) is matched one-to-one to the not yet matched true line with which it has the largest wavelength overlap. We have a TP if a detected line is matched to a true line and the predicted label is equal to the true label. Detected lines that are classified but not matched to any true line are FPs. In case the predicted label is different from the true label, we have an FN for the true class and an FP for the predicted class. The FNs also take into account true lines that are not detected.

\begin{figure*}
    \sidecaption
    \includegraphics[width=6cm]{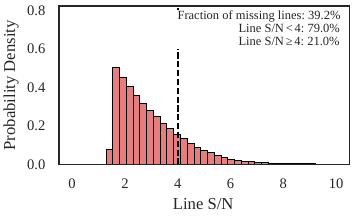}\includegraphics[width=6cm]{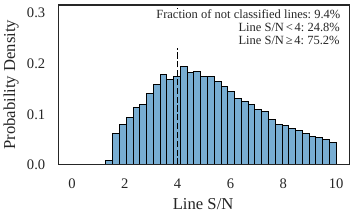}
    \caption{Probability densities of line ${\mathrm{S}/\mathrm{N}}$ of missing lines (left) and of true lines that are detected but not classified (right). The vertical dashed line shows the threshold of about ${90\%}$ completeness. The fraction with respect to the whole sample is annotated, together with the fraction of data in the two ${\mathrm{S}/\mathrm{N}}$ regions (fraction with respect to the subsample).}
    \label{fig:missingSNR}
\end{figure*}

Figure~\ref{fig:missingSNR} shows the line ${\mathrm{S}/\mathrm{N}}$ probability density function for the missing lines and for true lines that are detected but not classified.
About ${39\%}$ of the lines in our mock spectra were not detected; we call them missing lines. About ${80\%}$ of the missing lines have a line ${\mathrm{S}/\mathrm{N} < 4}$, which is the regime where the detection NN performance drops significantly \citep[${90\%}$ completeness at ${\mathrm{S}/\mathrm{N} = 3.9}$ and ${<50\%}$ at ${\mathrm{S}/\mathrm{N} \approx 2.0}$,][]{mangola2026unet}.
Therefore, the large fraction of missing lines is due to low-${\mathrm{S}/\mathrm{N}}$ lines that are difficult to detect.
Instead, about ${15\%}$ of the detected true lines (${9.4\%}$ of all the true lines) are not classified.
Among them, about ${75\%}$ of lines have a line ${\mathrm{S}/\mathrm{N} \geq 4}$. However, our classification hinges on the presence of multiplets, and hence the performance is still affected for lines close to the ${\mathrm{S}/\mathrm{N} \geq 4}$ threshold. For example, in the \ion{C}{iv} doublet, the ratio between the ${\mathrm{S}/\mathrm{N}}$ of the two transitions is around 2. In the case of a line of \ion{C}{iv}${\lambda 1548}$ with a ${\mathrm{S}/\mathrm{N} = 6}$, the corresponding \ion{C}{iv}${\lambda 1550}$ has a ${\mathrm{S}/\mathrm{N} = 3}$, falling in the region where the line detection NN is not complete, leading to the \ion{C}{iv}${\lambda 1548}$ being not classified or misclassified.

\begin{figure*}[!t]
    \centering
    \resizebox{\hsize}{!}{\includegraphics{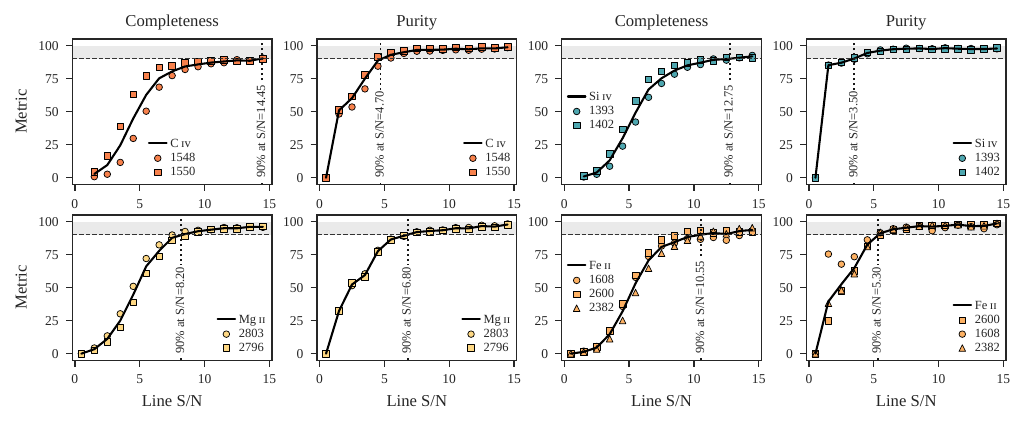}}
    \caption{Completeness (odd columns) and purity (even columns) as a function of line ${\mathrm{S}/\mathrm{N}_\mathrm{line}}$ for \ion{C}{iv}, \ion{Si}{iv}, \ion{Mg}{ii}, and \ion{Fe}{ii}, with the last bin including all lines with ${\mathrm{S}/\mathrm{N}_\mathrm{line} > 14}$. Solid lines show the metric for the full ion class, while symbols represent individual transitions ordered by oscillator strength (from strongest to weakest: circle, square, triangle, diamond). The vertical dotted line marks the ${\mathrm{S}/\mathrm{N}_\mathrm{line}}$ at which the metric reaches ${90\%}$ (or ${80\%}$ when ${90\%}$ is not achieved), the horizontal dashed line indicates the ${90\%}$ level, and the shaded region highlights the ${90\%}$--${100\%}$ range. All the ions are shown in Fig.~\ref{fig:metrics_all}.}\label{fig:metrics}
\end{figure*}

We report the confusion matrices in Appendix~\ref{app:cm}. Once only lines with ${\mathrm{S}/\mathrm{N}_\mathrm{line} > 4}$ are considered, the general completeness reaches around ${70\%}$, and the general purity reaches around ${80\%}$ for most metals.
Most fake lines (about ${92\%}$), i.e., noise detected as an absorption feature, remain unclassified. We conclude that the performance bottleneck is due to the detection algorithm more than to the classification step.
Finally, we checked the metrics as a function of the line ${\mathrm{S}/\mathrm{N}}$ (see Fig.~\ref{fig:metrics} for the strong transitions and Appendix~\ref{app:metrics} for all the ions).
For the strong transitions (\ion{C}{iv}, \ion{Fe}{ii}, \ion{Mg}{ii}, and \ion{Si}{iv}) we achieve good performance, reaching ${80\%}$ or ${90\%}$ completeness at medium-high ${\mathrm{S}/\mathrm{N}_\mathrm{line}}$ (${\mathrm{S}/\mathrm{N}_\mathrm{line} >7}$).
Since \texttt{PILOT} relies mainly on the positions of absorption features, and uses the EW ratios only as a loose consistency check between the optically thin and thick limits, the completeness and purity do not reach ${100\%}$ by construction. High ${\mathrm{S}/\mathrm{N}_\mathrm{line}}$ absorption lines are, on average, in bright quasar spectra where the total number of lines increases. Since \texttt{PILOT} looks only at the wavelength difference between centroids, a high number of lines also increases the chance that lines of different species are randomly at the expected wavelengths of other metals.
The low purity or noisy behavior of some species, e.g., \ion{Mn}{ii}, \ion{S}{ii}, or \ion{Zn}{ii} (Fig.~\ref{fig:metrics_all}), can be explained by their very low fraction that does not exceed ${0.6\%}$.
For these cases, a few misclassifications of other species can have disruptive effects on their metrics.

Metals with a single transition, instead, are notoriously difficult to classify due to the degeneracy between the transition and redshift (the same line can be classified as two or more ions simply by associating a different redshift), and our algorithm is not immune to the lack of information that is available instead in multiplets. This is reflected in the lower completeness, even though they reach a very high purity. This happens because of the hierarchical classification of the algorithm and because the EW-ratio check cannot be applied to a line without a companion transition of the same ion. If a line of an ion with a single transition is separated from another line by the expected separation of a doublet within the tolerance, it gets misclassified. If it belongs to the same system found by a multiplet, it is correctly classified.

\section{Application to DESI data}\label{sec:desi}

\begin{figure}
    \centering
    \resizebox{\hsize}{!}{\includegraphics{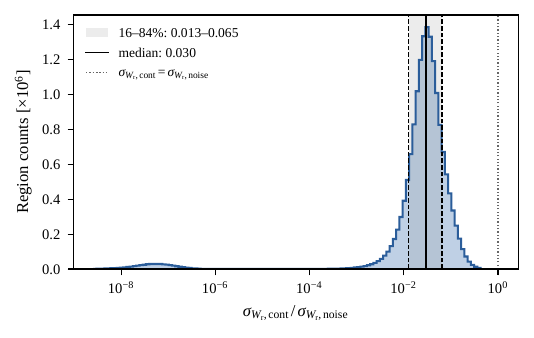}}
    \caption{Distribution of the ratio between the continuum and photon-noise contributions to the equivalent-width uncertainty, ${\sigma_{W_\mathrm{r},\mathrm{cont}}/\sigma_{W_\mathrm{r},\mathrm{noise}}}$. The solid line marks the median (0.030) and the dashed lines and gray band the 16th--84th percentile range (0.013--0.065). The dotted line marks where the two terms would be equal; no region reaches it. The secondary population near ${10^{-8}}$--${10^{-7}}$ (${3.0\%}$ of the regions) consists of regions with an extremely large photon-noise error.}\label{fig:deltaW_ratio}
\end{figure}

As a final test, we applied the full pipeline, including continuum fitting \citep{pistis2025continuum}, line detection \citep{mangola2026unet}, and line classification to the DESI observations (see Appendix~\ref{app:cont} for the checks done on the performance of the continuum fitting and Appendix~\ref{app:exmplDESI} for examples of the classification of metal doublets). 
The continuum fitting model has been fine-tuned by fitting the whole sample of spectra with \texttt{nmfqsofit}\footnote{\url{https://github.com/abhi0395/nmfqsofit/}} \citep{anand2021qsoabs} and selecting ${10\,000}$ well-fitted spectra with a flat ${\mathrm{S}/\mathrm{N}_\mathrm{spec}}$ distribution.
For the DESI spectra, we relax the assumption of an error-free continuum in Eq.~\ref{eq:snr}, as the continuum is predicted by the autoencoder rather than known.
Since a misplaced continuum shifts all the pixels of an absorption line coherently, we model its uncertainty as a fractional offset ${\epsilon}$ of the continuum level, which contributes to the error of the EW as
\begin{equation}
    \sigma_{W_\mathrm{r},\mathrm{cont}} = \epsilon\,\Delta\lambda\displaystyle\sum_{i = \mathrm{px}_i}^{\mathrm{px}_f} f_i ,
\label{eq:ew_cont}
\end{equation}
and we add it in quadrature to the photon-noise term of Eq.~\ref{eq:snr}, ${\sigma_{W_\mathrm{r},\mathrm{tot}} = \sqrt{\sigma_{W_\mathrm{r},\mathrm{noise}}^2 + \sigma_{W_\mathrm{r},\mathrm{cont}}^2}}$, before computing ${\mathrm{S}/\mathrm{N}_\mathrm{line}}$ with Eq.~\ref{eq:snr_line}.
We measured ${\epsilon}$ as a function of the median ${\mathrm{S}/\mathrm{N}}$ per pixel of the spectrum from noise-degradation tests of the continuum autoencoder, as the scatter (${1.4826}$ times the median absolute deviation) of the predicted continuum level around the reference one: ${\epsilon}$ decreases from ${\simeq 3\%}$ at ${\mathrm{S}/\mathrm{N} \simeq 0.5}$ to ${\simeq 0.5\%}$ at ${\mathrm{S}/\mathrm{N} \gtrsim 13}$, and we interpolate it in ${\log\,\mathrm{S}/\mathrm{N}}$ for each spectrum.
Figure~\ref{fig:deltaW_ratio} shows the ratio of the two terms over the catalog. The noise term is dominant. The median contribution of the continuum term is ${3\%}$ of the photon-noise error, the 16th--84th percentile range is ${1.3}$--${6.5\%}$, and in no region does it exceed the photon-noise term. Because the two terms add in quadrature, the continuum uncertainty increases the total EW error by less than ${0.1 \%}$ in the median case. The EW uncertainties of the catalog are therefore dominated by photon noise, and the continuum model contributes negligibly to them. A small secondary population of regions (${3.0\%}$) has ratios of ${10^{-8}}$--${10^{-7}}$. These regions have very large photon-noise errors, with median ${\sigma_{W_\mathrm{r},\mathrm{noise}} \sim 4\times10^{4}}$~\AA\ and ${\mathrm{S}/\mathrm{N}_\mathrm{line} \sim 10^{-5}}$, and are effectively unconstrained measurements.

In ${129\,601}$ continuum-normalized quasar spectra, the line identification NN algorithm found ${17\,463\,662}$ absorption lines, of which ${2\,744\,034}$ absorption lines had ${\mathrm{S}/\mathrm{N}_\mathrm{line} > 4}$.
Among the whole sample of absorption lines, using the algorithm developed in this work, we classified ${201\,626}$ lines as \ion{C}{iv}${\lambda 1548}$ with a ${\mathrm{S}/\mathrm{N}_\mathrm{line} > 1.5}$ in the wavelength range ${[1322, 1508]\ \AA}$ \citep{anand2025civ}.

\begin{figure*}
    \centering
    \resizebox{\hsize}{!}{\includegraphics{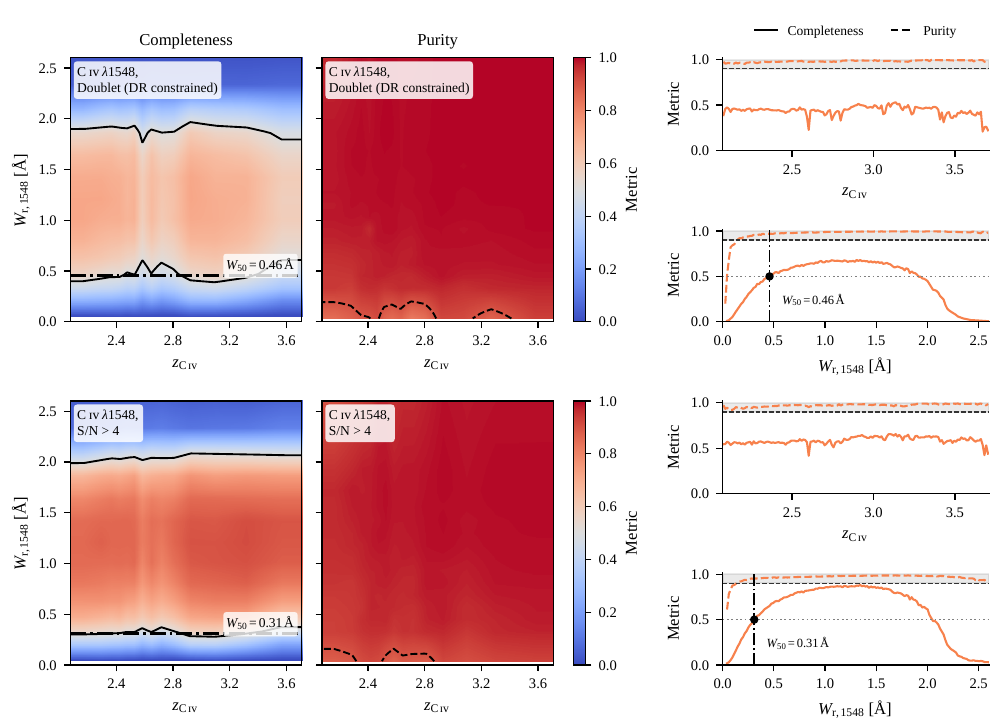}}
        \caption{Completeness (left column), ${C(W_\mathrm{r}, z)}$, and purity (middle column), ${P(W_\mathrm{r}, z)}$, for the \ion{C}{iv}${\lambda 1548}$ transition derived by applying the end-to-end pipeline to the DESI spectra with injected lines, for the subsample where a strict doublet constraint is applied (top row) or a threshold on the ${\mathrm{S}/\mathrm{N}_\mathrm{line}>4}$ is applied (bottom row). Completeness is shown at the injected EW, and purity at the measured redshift and EW. The maps show the interpolation on a denser grid. The lower completeness at ${z \sim 2.6}$ is due to the presence of a sky line in that region (${\lambda_\mathrm{obs} \sim 5600\ \AA}$). The solid black lines mark the ${50\%}$ level, the dashed black lines the ${90\%}$ purity level, and the dash-dotted line the EW at which the completeness, collapsed over redshift, reaches ${50\%}$ (${W_{\mathrm{r},50\%}}$).  The right column shows the completeness (solid) and purity (dashed) as a function of redshift (upper panels) and EW (lower panels), collapsed over the other dimension, with the ${90\%}$--${100\%}$ range shaded.}\label{fig:cwz}
\end{figure*}

As a physical test of the performance of the pipeline, we compute the rest-frame equivalent-width distribution function of \ion{C}{iv} absorbers, ${f(W_\mathrm{r})}$, defined as the number of absorbers per unit equivalent width per unit absorption pathlength. For a given redshift interval ${[z_1,z_2]}$ and equivalent-width bin ${[W_{\mathrm{r},i}, W_{\mathrm{r},i}+\Delta W_{\mathrm{r},i}]}$, the estimator is defined as \citep{storrielombardi1996fN, storrielombardi2000fN, cooksey2013civ, dodorico2010civ, dodorico2022siiv, hasan2020civ, anand2025civ}
\begin{equation}
    f(W_{\mathrm{r},i}) \;=\; \frac{N_{\mathrm{corr},\ i}}{\Delta W_{\mathrm{r},i} \, \Delta X(W_{\mathrm{r},i})} ,
\end{equation}
where ${N_{\mathrm{corr},\ i}}$ is the number of absorbers corrected for completeness in the bin and ${\Delta X(W_{\mathrm{r},i})}$ is the effective absorption pathlength accessible to absorbers of strength ${W_{\mathrm{r},i}}$.
Each detected absorber is assigned a weight equal to the ratio of the purity and the completeness of its sample,
\begin{equation}
    w_j = \frac{P(W_{\mathrm{r},j}, z_j)}{C(W_{\mathrm{r},j}, z_j)} ,
\end{equation}
where ${C(W_\mathrm{r},z)}$ and ${P(W_\mathrm{r},z)}$ are the completeness and purity of the sample. Both are measured by injecting mock absorbing clouds, generated with the \texttt{NMF-PM} algorithm and convolved with the DESI line spread function, into ${6000}$ DESI spectra with flat ${\mathrm{S}/\mathrm{N}_\mathrm{spec}}$ and redshift distributions and a low number of detected lines, and by processing them with the full pipeline (see Fig.~\ref{fig:cwz}).
The injected clouds are uniform in absorber redshift and in the EW of the strong line, with more than ${3\times10^6}$ injected strong lines per ion (${1.92 < z_\mathrm{abs} < 3.68}$ and ${0.04 < W_{\mathrm{r},1548} < 2.6\ \AA}$ for \ion{C}{iv}) with uniform distribution in this space.
No doublet-ratio criterion is imposed on the injected absorbers, and the line widths are not drawn from a parametric distribution. Each cloud is taken from a library of absorbers built with the WEAVE mock generator (Sect.~\ref{subsec:weave}), with \texttt{NMF-PM} velocity profiles. To reach the target EW, a cloud is drawn from the ${100}$ clouds of the library whose strong-line EW is closest to the target, and its column densities are rescaled by a common factor (${\log N_\ion{C}{iv} \leq 16}$), keeping the velocity profile. Both members of the doublet share the same column density and velocity profile, so the doublet ratio follows from the curve of growth and lies between the optically thick (${W_{\mathrm{r},1548}/W_{\mathrm{r},1550} = 1}$) and optically thin (${W_{\mathrm{r},1548}/W_{\mathrm{r},1550} \simeq 2}$) limits. The doublet-ratio check of \texttt{PILOT} (Sect.~\ref{sec:method}) is therefore applied only to the measured EWs, and its losses are included in ${C}$.

A recovered system is defined by matching, in each injected spectrum, the absorption regions returned by the pipeline to the injected lines. Each injected doublet contributes two true lines, its strong and weak members, each described by the observed-frame wavelength interval that contains ${5\%}$--${95\%}$ of its absorbed flux. Each detected region, i.e., the interval between the first and last pixel of a U-Net mask region, is assigned to the not yet matched injected line with which it has the largest wavelength overlap, so that the matching is one-to-one; regions that do not overlap any injected line remain unmatched. An injected \ion{C}{iv} absorber is recovered if the region matched to its ${\lambda1548}$ member is classified by \texttt{PILOT} as \ion{C}{iv}${\lambda1548}$ and passes the selection of the sample (the doublet constraint or ${\mathrm{S}/\mathrm{N}_\mathrm{line}>4}$), which uses measured quantities only. The completeness is then
\begin{equation}
    C(W_\mathrm{r}, z) = \frac{N_\mathrm{rec}(W_\mathrm{r}, z)}{N_\mathrm{inj}(W_\mathrm{r}, z)} ,
\end{equation}
where ${N_\mathrm{inj}}$ is the number of injected \ion{C}{iv}${\lambda1548}$ lines, binned at their injected redshift and EW, and ${N_\mathrm{rec}}$ is the number of recovered ones, binned at their measured redshift and EW, so that ${C}$ includes the migration of EWs between bins.
The purity is
\begin{equation}
    P(W_\mathrm{r}, z) = \frac{N_\mathrm{TP}(W_\mathrm{r}, z)}{N_\mathrm{sel}(W_\mathrm{r}, z)} ,
\end{equation}
where ${N_\mathrm{sel}}$ is the number of regions classified as \ion{C}{iv}${\lambda1548}$ that pass the selection of the sample, and ${N_\mathrm{TP}}$ is the number of those matched to the ${\lambda1548}$ member of an injected \ion{C}{iv} doublet, both binned at the measured redshift and EW. Selected regions matched to the weak member of the doublet, to a line of another ion, or to no injected line are false positives. The exception is unmatched regions that overlap an absorption region already detected in the same spectrum before the injection: these are real absorbers of the host spectrum, whose identity is unknown, and are excluded from ${N_\mathrm{sel}}$.
${C}$ and ${P}$ are computed separately for the doublet-constrained and the ${\mathrm{S}/\mathrm{N}_\mathrm{line} > 4}$ samples, on ${14\times15}$ quantile bins in redshift and EW, in spectra with ${\mathrm{S}/\mathrm{N}_\mathrm{spec} > 2}$, using only the injected and detected lines that fall inside the \ion{C}{iv} search window (${[1322, 1508]\ \AA}$).
The drop in completeness at ${W_{\mathrm{r},1548}^\mathrm{injected} > 1.5}$ is due to the blending of the two transitions of \ion{C}{iv} with each other, the limitation of the pipeline to detect a single absorption region, and the limitation to calculate a single centroid per region. 
However, in the full sample only ${6.3\%}$ of the \ion{C}{iv}${\lambda 1548}$ have measured ${W_{\mathrm{r},1548} > 1.5\ \AA}$, a fraction that drops to ${1.0\%}$ for ${\mathrm{S}/\mathrm{N}_\mathrm{spec} > 2}$. This effect is then negligible for the calculation of the ${f(W_\mathrm{r})}$ distribution. We aim to further address this in future applications.

\begin{figure}
    \centering
    \resizebox{\hsize}{!}{\includegraphics{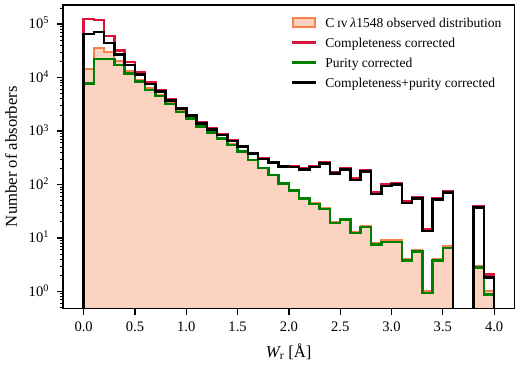}}
        \caption{Equivalent width distribution of the \ion{C}{iv}${\lambda 1548}$ absorbers: observed (filled), and corrected for completeness (${1/C}$, red), purity (${P}$, green), and both (${P/C}$, black).}\label{fig:ewdist}
\end{figure}

The corrected number of absorbers in bin ${i}$ is then
\begin{equation}
    N_{\mathrm{corr},\ i} = \sum_{j \in i} w_j .
\end{equation}
The associated counting uncertainty is computed from the quadratic sum of weights,
\begin{equation}
    \sigma_{N_i} = \left( \sum_{j \in i} w_j^2 \right)^{1/2},
\end{equation}
which reduces to Poisson statistics in the limit of unit weights.
Figure~\ref{fig:ewdist} shows the EW distribution of the observed sample and its completeness-corrected, purity-corrected, and completeness- and purity-corrected versions. The completeness correction dominates below ${W_\mathrm{r} \simeq 0.5\ \AA}$, while the purity correction is small at all EWs: it lowers the corrected counts by up to a factor of two below ${0.3\ \AA}$ and is negligible above ${\simeq 0.5\ \AA}$.

The effective absorption pathlength is evaluated independently for each equivalent-width bin, using the left edge of the bin ${W_{\mathrm{r},i}}$ as the minimum detectable equivalent width. This ensures that only quasars sensitive to absorbers of at least that strength contribute.
For a given minimum equivalent width ${W_{\mathrm{r},\min}}$ (see below), the pathlength is
\begin{equation}
    \Delta X(W_{\mathrm{r},\min}) \;=\; \int_{z_1}^{z_2} g(W_{\mathrm{r},\min}, z)\, \frac{dX}{dz}\, dz ,
\end{equation}
where ${dX/dz}$ is the absorption distance element, computed from the adopted cosmology, and
\begin{equation}
    g(W_{\mathrm{r},\min}, z) = \sum_q H(z - z_{q,\min})\,H(z_{q,\max} - z)\,H[C(W_{\mathrm{r},\min},z)] .
\end{equation}
Here, ${z_{q,\min}}$ and ${z_{q,\max}}$ define the \ion{C}{iv} search redshift window of quasar ${q}$, and ${H}$ is the Heaviside step function. The last term enforces that the survey has non-zero completeness for absorbers of strength ${W_{\mathrm{r},\min}}$ at redshift ${z}$.
The integral is evaluated numerically over a finely sampled redshift grid.
To account for the finite EW bin width, we estimate the uncertainty on the pathlength as
\begin{equation}
    \sigma_{\Delta X,i} = \left| \Delta X(W_{\mathrm{r},i}) - \Delta X(W_{\mathrm{r},i} + \tfrac{1}{2}\Delta W_{\mathrm{r},i}) \right| .
\end{equation}

Uncertainties on ${f(W_\mathrm{r})}$ include four independent contributions: i) counting statistics from the weighted absorber counts, ii) pathlength uncertainty from the EW-dependent ${\Delta X(W_\mathrm{r})}$, iii) completeness uncertainty, and iv) purity uncertainty, taken as the binomial errors of ${C}$ and ${P}$ in the injection bin of each absorber, ${\sigma_C/C}$ and ${\sigma_P/P}$.
The total relative uncertainty on ${f(W_{\mathrm{r},i})}$ is then
\begin{equation}
\left( \frac{\sigma_{f,i}}{f(W_{\mathrm{r},i})} \right)^2 =
\left( \frac{\sigma_{N_i}}{N_{\mathrm{corr},\ i}} \right)^2 +
\left( \frac{\sigma_{\Delta X,i}}{\Delta X(W_{\mathrm{r},i})} \right)^2 +
\left( \frac{\sigma_C}{C} \right)^2 +
\left( \frac{\sigma_P}{P} \right)^2 .
\end{equation}
The absolute uncertainty follows as
\begin{equation}
    \sigma_{f,i} = f(W_{\mathrm{r},i})\,
\sqrt{
\left( \frac{\sigma_{N_i}}{N_{\mathrm{corr},\ i}} \right)^2 +
\left( \frac{\sigma_{\Delta X,i}}{\Delta X(W_{\mathrm{r},i})} \right)^2 +
\left( \frac{\sigma_C}{C} \right)^2 +
\left( \frac{\sigma_P}{P} \right)^2
}.
\end{equation}
The EW bins are logarithmic, ${0.1}$\,dex wide, and adjacent bins are merged, starting from the largest EW, until each contains at least ${20}$ absorbers. The bins are built separately below, inside, and above the fitted EW range defined below, so that no bin straddles its limits. Each binned point is placed at the ${P/C}$-weighted mean EW of its absorbers.

The equivalent-width distribution function is modeled as a \cite{schecter1976lumfunct} function \citep{hasan2020civ},
\begin{equation}
    f(W_\mathrm{r}) = N_\star \left(\frac{W_\mathrm{r}}{W_{\mathrm{r},\star}}\right)^{\alpha} \exp\left(-\frac{W_\mathrm{r}}{W_{\mathrm{r},\star}}\right),
\end{equation}
where ${\alpha}$ is the power-law slope at low EW, ${W_{\mathrm{r},\star}}$ is the EW at which the exponential cutoff starts, and ${N_\star}$ is the normalization.
\cite{cooksey2010civ, cooksey2013civ} and \cite{anand2025civ} parameterized ${f(W_\mathrm{r})}$ with an exponential, ${f(W_\mathrm{r}) \propto \exp(-W_\mathrm{r}/W_{\mathrm{r},0})}$, which describes the distribution well above their completeness limits (${W_\mathrm{r} \gtrsim 0.6\ \AA}$) but flattens toward lower EWs, where the distribution keeps rising as a power law \citep{hasan2020civ}. Since our completeness extends below these limits, we adopt the Schechter function, which reduces to a power law at ${W_\mathrm{r} \ll W_{\mathrm{r},\star}}$ and to an exponential at ${W_\mathrm{r} \gg W_{\mathrm{r},\star}}$, and we use it for the comparison with all the literature studies.
The binned points are used for display only: the model is fitted to the individual absorbers with an unbinned maximum-likelihood approach.
In a given redshift bin, the detected absorbers with ${W_{\mathrm{r},\mathrm{lo}} \leq W_{\mathrm{r},j} \leq W_{\mathrm{r},\mathrm{hi}}}$ are treated as a Poisson process in ${W_\mathrm{r}}$ with rate
\begin{equation}
    \lambda(W_\mathrm{r}) = f(W_\mathrm{r})\,A(W_\mathrm{r}), \qquad
    A(W_\mathrm{r}) = \int_{z_1}^{z_2} g(W_\mathrm{r}, z)\, \frac{C(W_\mathrm{r}, z)}{P(W_\mathrm{r}, z)}\, \frac{dX}{dz}\, dz ,
\end{equation}
which is the forward model of the weighted estimator above, since the expected sum of the weights ${P/C}$ in an EW interval ${dW_\mathrm{r}}$ is ${f(W_\mathrm{r})\,\Delta X\,dW_\mathrm{r}}$.
Up to terms independent of the parameters, the log-likelihood is
\begin{equation}
    \ln \mathcal{L} = \sum_j \ln f(W_{\mathrm{r},j}) - \int_{W_{\mathrm{r},\mathrm{lo}}}^{W_{\mathrm{r},\mathrm{hi}}} f(W_\mathrm{r})\,A(W_\mathrm{r})\,dW_\mathrm{r} ,
\end{equation}
where the sum depends on the data only through the number of absorbers, ${\sum_j \ln W_{\mathrm{r},j}}$, and ${\sum_j W_{\mathrm{r},j}}$.
Fits are performed independently in each redshift bin, over the EW range where the completeness at the median redshift of the bin is reliable. The lower limit ${W_{\mathrm{r},\mathrm{lo}}}$ is the EW at which ${C}$ reaches ${10\%}$. The upper limit ${W_{\mathrm{r},\mathrm{hi}}}$ is the EW above the completeness peak at which ${C}$ drops below ${30\%}$ (${W_{\mathrm{r},\mathrm{hi}} \simeq 2.0}$--${2.2\ \AA}$). Above it, the completeness falls steeply because of the blending of the doublet, and the ${1/C}$ correction becomes unreliable.
We sample the posterior of ${\theta = (\log N_\star, \alpha, \log W_{\mathrm{r},\star})}$ with a Markov chain Monte Carlo (MCMC) approach and flat priors.
To include the uncertainty of ${C}$ and ${P}$, we redraw both ${100}$ times from the binomial errors of the injection cells, find the maximum of ${\ln \mathcal{L}}$ for each redraw, and shift each posterior sample by the offset of a randomly chosen redraw from the nominal maximum. This contribution is about a quarter of the statistical error, owing to the more than ${10^4}$ injected lines per cell.

\begin{figure*}
    \centering
    \resizebox{\hsize}{!}{\includegraphics{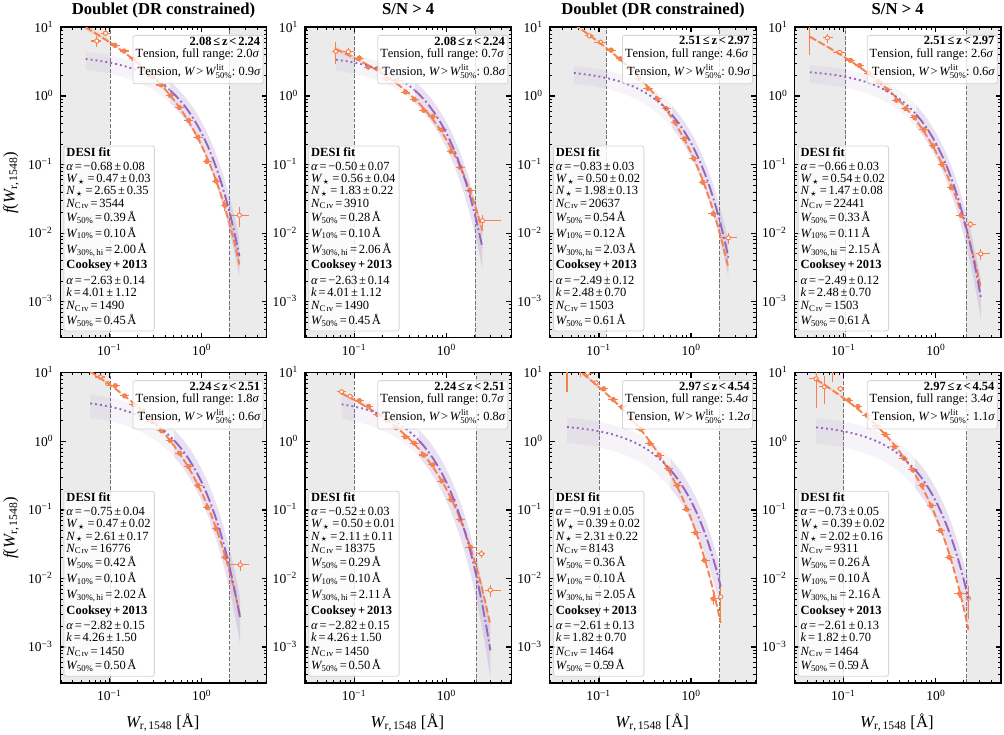}}
    \caption{Equivalent width frequency distributions for different redshift bins for the \ion{C}{iv}${\lambda 1548}$ line (orange dots), its fit (red dashed line), and comparison with \cite{cooksey2013civ} (purple dot-dashed line) for the doublet-constrained (odd columns) and ${\mathrm{S}/\mathrm{N}_\mathrm{line}>4}$ (even columns) samples. The shaded areas are the fit confidence intervals (${1\,\sigma}$). The vertical dashed black lines mark the fitted EW range, from the EW at which the completeness reaches ${10\%}$ to the EW above the completeness peak at which it drops below ${30\%}$; the points in the shaded gray areas (open symbols) are outside it. The dotted line and the light shaded area are the extrapolation at low-EW of the fit done by \cite{cooksey2013civ}. The tension is computed over the full EW range of the binned points and for the range ${W_\mathrm{r} \geq W_{\mathrm{r},50\%}^\mathrm{lit}}$.}\label{fig:fow_cooksey}
\end{figure*}

\begin{figure}
    \centering
    \resizebox{\hsize}{!}{\includegraphics{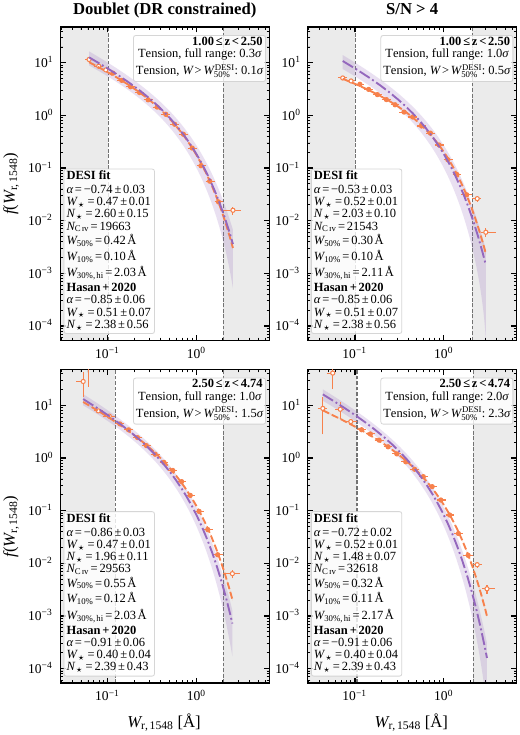}}
    \caption{Equivalent width frequency distributions for different redshift bins for the \ion{C}{iv}${\lambda 1548}$ line (orange dots), its fit (red dashed line), and comparison with \cite{hasan2020civ} (purple dot-dashed line) for the doublet-constrained (left column) and ${\mathrm{S}/\mathrm{N}_\mathrm{line}>4}$ (right column) samples. The shaded areas are the fit confidence intervals (${1\,\sigma}$). The vertical dashed black lines mark the fitted EW range, from the EW at which the completeness reaches ${10\%}$ to the EW above the completeness peak at which it drops below ${30\%}$; the points in the shaded gray areas (open symbols) are outside it. The tension is computed over the full EW range of the binned points and for the range ${W_\mathrm{r} \geq W_{\mathrm{r},50\%}}$ of each sample, above the ${50\%}$ completeness limit of \cite{hasan2020civ}.}\label{fig:fow_hasan}
\end{figure}

\begin{figure*}
    \centering
    \resizebox{\hsize}{!}{\includegraphics{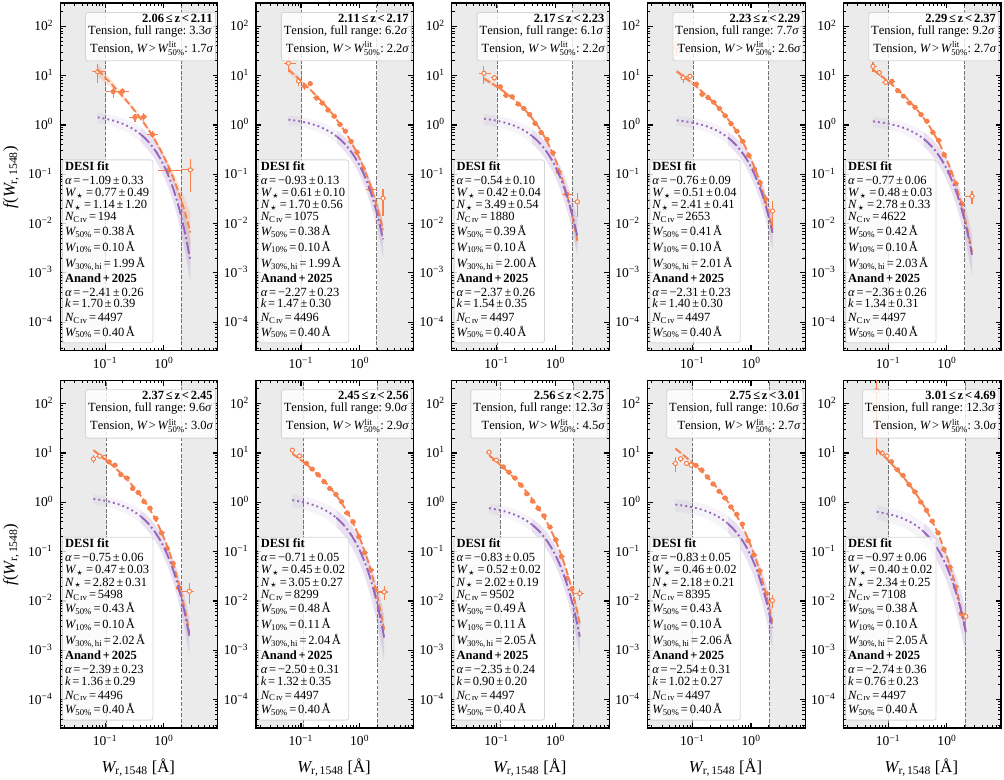}}
    \caption{Equivalent width frequency distributions in the redshift bins of \cite{anand2025civ} for the \ion{C}{iv}${\lambda 1548}$ line of the doublet-constrained sample (orange dots), its fit (red dashed line), and comparison with \cite{anand2025civ} (purple dot-dashed line). The shaded areas are the fit confidence intervals (${1\,\sigma}$). The vertical dashed black lines mark the fitted EW range, from the EW at which the completeness reaches ${10\%}$ to the EW above the completeness peak at which it drops below ${30\%}$; the points in the shaded gray areas (open symbols) are outside it. The dotted line and the light shaded area are the extrapolation at low-EW of the fit done by \cite{anand2025civ}. The tension is computed over the full EW range of the binned points and for the range ${W_\mathrm{r} \geq W_{\mathrm{r},50\%}^\mathrm{lit}}$. The full figure, including the ${\mathrm{S}/\mathrm{N}_\mathrm{line}>4}$ sample, is shown in Fig.~\ref{fig:fow_anand_all}.}\label{fig:fow_anand}
\end{figure*}

We compared our results with the equivalent-width distribution function measured by \citet{cooksey2013civ} (see Fig.~\ref{fig:fow_cooksey}), \citet{hasan2020civ} (see Fig.~\ref{fig:fow_hasan}), and \citet{anand2025civ} (see Fig.~\ref{fig:fow_anand}; Appendix~\ref{app:fow_anand} includes the ${\mathrm{S}/\mathrm{N}_\mathrm{line}>4}$ sample).
The comparison with the literature is done assuming their redshift bins for the fairest comparison and the same cosmological values: WMAP5 cosmology \citep{komatsu2009wmap5} for \cite{cooksey2013civ, hasan2020civ} and Planck cosmology \citep{planck2016planck} for \cite{anand2025civ}.

For each redshift bin, we compare the DESI and literature fits on a common grid of rest-frame equivalent widths ${W_\mathrm{r}}$, spanning the range of the binned DESI points. The DESI curve and its ${1\,\sigma}$ envelope are the median and half the 16th--84th percentile range of ${f(W_\mathrm{r})}$ over the posterior samples, so that the correlations between the parameters are retained. The envelope of the literature fits is propagated from the published parameter uncertainties, assuming Gaussian, independent errors.
At each point on the grid, we define the pull between the two fits as
\begin{equation}
    \chi(W_\mathrm{r}) = \frac{f_{\rm DESI}(W_\mathrm{r}) - f_{\rm lit}(W_\mathrm{r})}
                    {\sqrt{\sigma_{f,\rm DESI}^2(W_\mathrm{r}) + \sigma_{f,\rm lit}^2(W_\mathrm{r})}} .
\end{equation}
The global tension is then the root-mean-square of the pull over the full
${W_\mathrm{r}}$ range,
\begin{equation}
    \mathcal{T}_{\rm full} = \sqrt{\left\langle \chi^2(W_\mathrm{r}) \right\rangle} ,
\end{equation}
and we additionally report the tension restricted to the high-completeness
regime ${W_\mathrm{r} \geq W_{\mathrm{r},50\%}}$, where ${W_{\mathrm{r},50\%}}$ is the ${50\%}$ completeness limit of the literature study when quoted \citep{cooksey2013civ, anand2025civ}, and that of our sample otherwise \citep{hasan2020civ},
\begin{equation}
    \mathcal{T}_{W_{\mathrm{r},50\%}} = \sqrt{\left\langle \chi^2(W_\mathrm{r}) \right\rangle_{W_\mathrm{r} \geq W_{\mathrm{r},50\%}}} .
\end{equation}
The full range extends below the completeness limits of the literature studies, where their fits are extrapolations, and the DESI fit is tightly constrained by the large number of absorbers. ${\mathcal{T}_{\rm full}}$ is therefore dominated by the low-EW end and is larger than ${\mathcal{T}_{W_{\mathrm{r},50\%}}}$, which is the meaningful comparison.
Because the tension is scaled by the uncertainties of both fits, it does not measure how much the two distributions differ: the same difference gives a small tension against a fit with large errors and a large one against a precise fit. We therefore also compute the ratio
\begin{equation}
    R(W_\mathrm{r}) = \frac{f_{\rm DESI}(W_\mathrm{r})}{f_{\rm lit}(W_\mathrm{r})}
\end{equation}
at ${W_\mathrm{r} = 0.6}$, 1.0 and 1.5\,\AA, all above the completeness limits of the literature studies and inside our fitted range. Its uncertainty is that of the literature fit, which dominates over the few-per-cent errors of the DESI fit. Table~\ref{tab:ratio_civ} gives the median ratio over the redshift bins of each comparison.
\begin{table*}
    \centering
    \caption{Ratio of the DESI \ion{C}{iv} frequency distribution to literature determinations.}
    \label{tab:ratio_civ}
    \begin{tabular*}{\textwidth}{l @{\extracolsep{\fill}} c c c c c c}
    \hline\hline
    \noalign{\smallskip}
    & \multicolumn{3}{c}{Doublet (DR constrained)} & \multicolumn{3}{c}{${\mathrm{S}/\mathrm{N}_\mathrm{line}>4}$} \\
    \cline{2-4} \cline{5-7}
    \noalign{\smallskip}
    Reference & 0.6\,\AA & 1.0\,\AA & 1.5\,\AA & 0.6\,\AA & 1.0\,\AA & 1.5\,\AA \\
    \hline
    \noalign{\smallskip}
    \cite{cooksey2013civ} & ${0.83\pm0.27}$ & ${0.68\pm0.22}$ & ${0.65\pm0.22}$ & ${0.78\pm0.25}$ & ${0.77\pm0.25}$ & ${0.88\pm0.31}$ \\
    \cite{hasan2020civ}   & ${1.10\pm0.36}$ & ${1.22\pm0.50}$ & ${1.38\pm0.73}$ & ${1.02\pm0.34}$ & ${1.32\pm0.55}$ & ${1.74\pm0.92}$ \\
    \cite{anand2025civ}   & ${2.05\pm0.55}$ & ${1.55\pm0.53}$ & ${1.32\pm0.66}$ & ${1.94\pm0.54}$ & ${1.73\pm0.64}$ & ${1.77\pm0.83}$ \\
    \hline
    \end{tabular*}
    \tablefoot{Median over the redshift bins of each reference of the ratio ${R(W_\mathrm{r})=f_{\rm DESI}(W_\mathrm{r})/f_{\rm lit}(W_\mathrm{r})}$ at ${W_\mathrm{r}=0.6}$, 1.0 and 1.5\,\AA, for the doublet-constrained and ${\mathrm{S}/\mathrm{N}_\mathrm{line}>4}$ samples. DR stands for doublet ratio. The uncertainties are the median over the bins of the uncertainty of ${R}$, set by the literature fit.}
\end{table*}

The sample used in this work covers only four of the ten redshift bins studied by \cite{cooksey2013civ}.
Above the completeness limit of \cite{cooksey2013civ}, the equivalent-width distribution function measured with DESI data agrees well with the SDSS DR7 QSO catalog \citep{schneider2010quasar} used by them.
We found a median tension of ${[3.3, 0.9]}$ (full and ${W_{\mathrm{r},50\%}}$) for the doublet-constrained sample and ${[1.7, 0.8]}$ (full and ${W_{\mathrm{r},50\%}}$) for the ${\mathrm{S}/\mathrm{N}_\mathrm{line}>4}$ sample.
Our ${f(W_\mathrm{r})}$ is 10--35\% lower than theirs between 0.6 and 1.5\,\AA\ (${R = 0.65}$--${0.88}$; Table~\ref{tab:ratio_civ}), within the ${\simeq35\%}$ uncertainty of their fits.

Our sample covers both redshift bins studied by \cite{hasan2020civ}, with almost half the sample in each bin.
They also fit the equivalent-width distribution function with a \cite{schecter1976lumfunct} function, so that the DESI and literature parameters can be compared directly: for the doublet-constrained sample we find ${\alpha = -0.74 \pm 0.03}$ and ${W_{\mathrm{r},\star} = 0.47 \pm 0.01\ \AA}$ at ${z < 2.5}$ and ${\alpha = -0.86 \pm 0.03}$ and ${W_{\mathrm{r},\star} = 0.47 \pm 0.01\ \AA}$ at ${z \geq 2.5}$, compared to ${\alpha = -0.85 \pm 0.06}$, ${W_{\mathrm{r},\star} = 0.51 \pm 0.07\ \AA}$ and ${\alpha = -0.91 \pm 0.06}$, ${W_{\mathrm{r},\star} = 0.40 \pm 0.04\ \AA}$ of \cite{hasan2020civ}.
Again, our measurement is in good agreement with the data from high-resolution and high-${\mathrm{S}/\mathrm{N}}$ quasar spectra from the High Resolution Echelle Spectrometer \citep[HIRES,][]{vogt1994hires} and the UV Echelle Spectrograph \citep[UVES,][]{dekker2000uves} spectrographs from the Keck and Very Large Telescope (VLT) observatories used by \cite{hasan2020civ}.
We found a median tension of ${[0.6, 0.8]}$ (full and ${W_{\mathrm{r},50\%}}$) for the doublet-constrained sample and ${[1.5, 1.4]}$ (full and ${W_{\mathrm{r},50\%}}$) for the ${\mathrm{S}/\mathrm{N}_\mathrm{line}>4}$ sample.
The two distributions agree within 10\% at 0.6\,\AA, and our ${f(W_\mathrm{r})}$ becomes progressively higher at larger ${W_\mathrm{r}}$ (${R = 1.2}$--${1.3}$ at 1\,\AA\ and 1.4--1.7 at 1.5\,\AA; Table~\ref{tab:ratio_civ}), within the 40--55\% uncertainty of their fits at these EWs.

Finally, we compared our results with \cite{anand2025civ}, which uses both DESI DR1, as used in this work, and DR2 (not publicly available).
Our ${f(W_\mathrm{r})}$ is higher than theirs in all redshift bins, but the ratios show that the two measurements are consistent within the uncertainties of their fits at ${W_\mathrm{r} \geq 1\ \AA}$: ${R = 1.55 \pm 0.53}$ and ${1.73 \pm 0.64}$ at 1\,\AA, and ${1.32 \pm 0.66}$ and ${1.77 \pm 0.83}$ at 1.5\,\AA, for the doublet-constrained and ${\mathrm{S}/\mathrm{N}_\mathrm{line}>4}$ samples (Table~\ref{tab:ratio_civ}), i.e. compatible with unity within ${\simeq1\,\sigma}$ in most redshift bins.
The largest ratios are found at the lowest EW, ${R \simeq 2}$ at 0.6\,\AA\ (1.5--2.3${\,\sigma}$ from unity), where the Schechter and exponential parameterizations diverge (our ${\alpha \simeq -0.5}$ to ${-1.1}$). The tension with \cite{anand2025civ} is therefore driven mainly by the low-EW end and by the different functional forms adopted, rather than by a uniform offset in normalization.
We found a median tension of ${[9.1, 2.7]}$ (full and ${W_{\mathrm{r},50\%}}$) for the doublet-constrained sample and ${[6.2, 2.6]}$ (full and ${W_{\mathrm{r},50\%}}$) for the ${\mathrm{S}/\mathrm{N}_\mathrm{line}>4}$ sample.
Moreover, the work of \cite{anand2025civ} seems to be the one that is most discrepant within the literature, as it also deviates at ${1\,\sigma}$ from the results of \cite{cooksey2013civ} and \cite{hasan2020civ}, as also noted by the authors. 

\section{Discussion}\label{sec:disc}

In this work, we presented a physically motivated algorithm for the automatic classification of metal absorption lines in quasar spectra and demonstrated its performance on both WEAVE-like mock data and DESI DR1 observations.  
The key feature of the method is that it relies on the physical separation of atomic transitions within a given ion, complemented by curve-of-growth limits on their EW ratios, without the need for spectral templates, line-profile fitting, or supervised training on labeled real data.  
This makes the algorithm easily interpretable, computationally efficient, and easily adaptable to different instruments and survey strategies.

\subsection{Performance of \texttt{PILOT}}

Tests on mock WEAVE-like spectra show that \texttt{PILOT} achieves high completeness and purity for the most common and astrophysically relevant ions, such as \ion{C}{iv}, \ion{Mg}{ii}, \ion{Fe}{ii}, and \ion{Si}{iv}.  
For these species, completeness reaches ${\sim80\%}$, and purity is typically above ${\sim90\%}$ when a corresponding detected line is available.  
The residual misclassifications are largely driven by the strong imbalance in the number of transitions across different ions, whereby even a small fraction of misidentified strong lines can significantly affect the apparent purity of rarer species.

The dominant limitation of the overall end-to-end pipeline (continuum estimation, line identification, and classification) is not the classification stage itself but the performance of the line-detection step for low-${\mathrm{S}/\mathrm{N}}$ lines.  
A substantial fraction of the true absorption features are missed when ${\mathrm{S}/\mathrm{N}_\mathrm{line} \lesssim 4}$ \citep[completeness at ${90\%}$,][]{mangola2026unet}, which directly propagates to a reduced completeness for the classification.  
This effect is particularly relevant for doublets with asymmetric oscillator strengths, such as \ion{C}{iv}, where the weaker component often falls below the detection threshold even when the stronger line is detected.  
Consequently, some genuine systems cannot be classified because the minimum requirement of multiple transitions is not met.
In contrast, the purity of \texttt{PILOT} remains less sensitive to ${\mathrm{S}/\mathrm{N}}$ than completeness, although this behavior is not universal. For several ions, purity rises faster than completeness and stays on a plateau over a wide range of ${\mathrm{S}/\mathrm{N}}$.
This behavior is especially important for applications that prioritize clean samples over completeness.

The comparison in terms of performance with previous studies that have tackled the problem of classification of ions is not straightforward, due to the heterogeneous approaches that can be found in the literature.
In the pipeline described in this work, the steps of detection and classification are separated and look indiscriminately for all ions/transitions. In contrast, the goal of most previous studies was to detect absorption features produced only by specific ions, for example \ion{Mg}{ii} \citep{zhao2019mgii, szakacs2023mgii} with an accuracy of ${\sim 95 \%}$ or \ion{Ca}{ii} \citep{xia2022caii} with an accuracy of ${98\%}$. Even though, in general, NNs perform better when trained for very specific goals, we obtain comparable performance for the main metal species, such as \ion{C}{iv}, \ion{Mg}{ii}, \ion{Fe}{ii}, and \ion{Si}{iv}. We find the results obtained to be encouraging, especially considering that our approach is designed for general-purpose applications rather than specific optimizations.  

\subsection{Physical validation using \ion{C}{iv} statistics}

A crucial validation of the pipeline is provided by measuring the \ion{C}{iv} equivalent-width distribution function from the DESI DR1 data.  
Despite the lower and non-constant spectral resolution (in contrast to the flat resolution assumed in WEAVE-like mocks) and heterogeneous ${\mathrm{S}/\mathrm{N}}$ of the DESI spectra, the recovered ${f(W_\mathrm{r})}$ is in good agreement with previous measurements based on SDSS and high-resolution spectroscopic samples.  
Across the redshift range explored, our measurements are consistent with the fits in the literature of \citet{cooksey2013civ} and \citet{hasan2020civ}, with a median tension of ${0.8}$--${1.4\, \sigma}$ above their completeness limits, while our ${f(W_\mathrm{r})}$ is higher than that of the more recent DESI-based analysis of \citet{anand2025civ}. The ratio between the two is consistent with unity within the uncertainties at ${W_\mathrm{r} \geq 1\ \AA}$, and reaches ${\simeq2}$ at 0.6\,\AA, where our Schechter fit and their exponential fit diverge. Against \citet{cooksey2013civ} and \citet{hasan2020civ}, our ${f(W_\mathrm{r})}$ differs by ${\lesssim35\%}$ at ${W_\mathrm{r}\le1}$\,\AA, within their uncertainties.
The studies of \citet{cooksey2013civ} and \citet{hasan2020civ} have ${50\%}$ completeness limits at ${W_\mathrm{r} = 0.6\ \AA}$ and ${W_\mathrm{r} = 0.05\ \AA}$, respectively. The difference with the limit found in this work explains the differences found at the low ${W_\mathrm{r}}$.

The agreement with independent datasets and methodologies indicates that the classification pipeline does not introduce significant systematic biases in the inferred absorber statistics, at least above the conservative completeness threshold adopted in this work.  
In particular, the use of a redshift- and EW-dependent completeness correction, calibrated by injecting mock absorbers into real DESI spectra, appears sufficient to recover robust population-level statistics.
The low-EW offset observed with respect to \citet{anand2025civ} makes the latter study stand out from the other compilations. However, such differences are not unexpected due to differences in line-detection strategies, completeness modeling, or treatment of blended systems, and highlight the importance of consistent definitions when comparing absorber catalogs derived from different pipelines.

\subsection{Advantages and limitations of the approach}

The main strength of the proposed \texttt{PILOT} lies in its simple methodology and minimal computational time.
The complete detection and classification pipeline for ${\sim 130\,000}$ DESI spectra is completed in about 5 hours with no multiprocessing, while the \texttt{qsoabsfind}\footnote{\url{https://github.com/abhi0395/qsoabsfind}} used by \cite{anand2025civ} processes the same number of spectra in around ${2.5}$ hours of multiprocessing on 256 CPU cores. 
Unlike machine-learning classifiers that require large, representative and accurately labeled training sets, our method can be applied directly to new surveys, provided that the list of atomic transitions and a reasonable (calibrated) velocity tolerance are specified. 

Nevertheless, the approach has intrinsic limitations.  
Ions with only a single observable transition cannot be robustly classified unless additional information is introduced, and are therefore characterized by lower completeness.  
Moreover, the algorithm does not attempt to model complex velocity substructure within absorption systems, which may lead to ambiguities in heavily blended regions or in spectra with very high line density.

One of the main sources of uncertainty is the domain shift between WEAVE-like mocks and DESI observed spectra. They differ in resolution, noise, and sky residuals. These differences mainly affect the continuum-fitting and line-detection performance, while the classifier performance is constrained by how well we detect the lines. However, the application to DESI data shows that \texttt{PILOT} can effectively perform on real data and allows us to recover the evolution of the equivalent-width frequency distribution in agreement with two literature studies \citep{cooksey2013civ, hasan2020civ}, with only one study \citep{anand2025civ} showing some tension (median ${\sim 2.7\,\sigma}$ above its completeness limit, driven by the low-EW end where the fitting functions differ), for both the doublet-constrained and the ${\mathrm{S}/\mathrm{N}_\mathrm{line}>4}$ samples.

Future improvements could include a probabilistic treatment of partially detected multiplets, a probabilistic use of the relative oscillator strengths beyond the current EW-ratio limits, or a tighter integration with the line-detection stage to propagate uncertainties more consistently.  
In addition, extending the mock-based completeness calibration to include a broader range of noise properties and continuum-fitting residuals will further strengthen the robustness of statistical measurements.

The application of this algorithm to very high-resolution datasets, such as the Spectral Quasar Absorption Database \citep[SQUAD,][]{murphy2019squad} spectra obtained with UVES, presents both opportunities and challenges. On one hand, the increased spectral resolution significantly improves the separation of absorption features, enabling more precise centroid measurements and, in principle, more reliable identification of multiplets based on their physical wavelength separations. On the other hand, high-resolution spectra resolve complex velocity substructures within individual absorption systems, often decomposing a single system into multiple narrow components. This complexity is not explicitly taken into account in the current implementation, which assumes a one-to-one correspondence between the detected features and transitions. As a result, the algorithm may either fragment a single physical system into multiple candidates or incorrectly associate components across nearby systems, especially if a fixed velocity tolerance is adopted. Furthermore, the larger number of detected features increases the computational cost and amplifies the dependence on the initial line-detection stage. Addressing these limitations will likely require incorporating a preliminary grouping of components in the velocity space and adopting adaptive matching criteria that scale with spectral resolution.

\section{Conclusions}\label{sec:concl}

In this work, we presented a fully automated and physically motivated pipeline for the classification of metal absorption lines in quasar spectra, designed to operate efficiently on the large datasets produced by current and forthcoming spectroscopic surveys.  
The method relies on the physical wavelength separation of atomic transitions within absorbing systems, with curve-of-growth limits on their EW ratios, and does not require template matching, Voigt-profile fitting, or supervised training on labeled observational data.

Using a large number of WEAVE-like mock spectra, we demonstrated that \texttt{PILOT} achieves high completeness and purity for the most common and astrophysically relevant ions, including \ion{C}{iv}, \ion{Mg}{ii}, \ion{Fe}{ii}, and \ion{Si}{iv}.  
When a detected counterpart is available, completeness typically reaches ${\sim80\%}$, while purity remains above ${\sim90\%}$ over a wide range of ${\mathrm{S}/\mathrm{N}}$ ratios.  
The primary limitation of the pipeline is associated with the detection of low-${\mathrm{S}/\mathrm{N}}$ (${\mathrm{S}/\mathrm{N}_\mathrm{line} < 4}$) absorption features, rather than with the classification stage itself.

We applied the complete pipeline to the DESI DR1 quasar spectra and constructed a catalog of \ion{C}{iv}${\lambda1548}$ absorbers.  
As a physical validation of the methodology, we measured the equivalent-width distribution function of \ion{C}{iv} absorbers over multiple redshift intervals.  
The resulting distributions are in good agreement with previous measurements from SDSS and high-resolution spectroscopic samples, such as Keck/HIRES and VLT/UVES, confirming that the pipeline does not introduce significant systematic biases above the adopted completeness threshold.

The approach presented here combines physical interpretability, computational efficiency, and scalability, making it well-suited for the analysis of next-generation surveys such as WEAVE-QSO and 4MOST.  
Its modular structure allows for straightforward adaptation to different instruments, resolutions, and science cases, and provides a robust framework for constructing large, homogeneous absorber catalogs.
Future developments will focus on improving the sensitivity to low-${\mathrm{S}/\mathrm{N}}$ lines, extending the classification to ions with single observable transitions, and applying the pipeline to forthcoming WEAVE observations to enable statistical studies of the metal enrichment and baryon cycle in the circumgalactic and intergalactic medium.

\section*{Data availability}

Supplementary materials with the trained models for all architectures are available on Zenodo for both quasar continuum (\url{https://doi.org/10.5281/zenodo.24500565}) and line detection (\url{https://doi.org/10.5281/zenodo.22711575}). \texttt{PILOT} is available on GitHub (\url{https://github.com/Franstis/PILOT}).

\begin{acknowledgements}
      We thank the Referee for insightful comments that have
      improved the content and presentation of this work. 
      F.~Pistis, M.~Fumagalli, and M.~Fossati have been supported by the European Union -- Next Generation EU, Mission 4, Component 1 CUP H53D23011030001.
      I.P.R. was supported by funding from the grant PID2023-151122NA-I00 by MICIU/AEI/10.13039/501100011033 and by ERDF/EU.
      M.G. acknowledges support from the Polish National Agency for Academic Exchange grant No. BPN/BEK/2024/1/00325/DEC/1.
      L.R.H. acknowledges support from the UK Science and Technology Facilities Council (STFC) in the form of grant ST/Y001028/1.
      W.J.P. has been supported by the Polish National Science Center project UMO-2023/51/D/ST9/00147.
      K.M. acknowledges support from the grant UMO-2024/53/B/ST9/00230 funded by the National Science Centre, Poland.
      This research used \texttt{Astropy} \citep{astropy2013, astropy2018}, \texttt{Keras} \citep{keras}, \texttt{NumPy} \citep{numpy}, \texttt{NMF-PM} \citep{longobardi2023codes}, \texttt{nmfqsofit} \citep{anand2021qsoabs}, \texttt{pandas} \citep{pandas}, \texttt{Scikit-learn} \citep{scikit-learn}, \texttt{SciPy} \citep{scipy}, and \texttt{TensorFlow} \citep{tensorflow}.
      This research used data obtained with the Dark Energy Spectroscopic Instrument (DESI). DESI construction and operations is managed by the Lawrence Berkeley National Laboratory. This material is based upon work supported by the U.S. Department of Energy, Office of Science, Office of High-Energy Physics, under Contract No. DE–AC02–05CH11231, and by the National Energy Research Scientific Computing Center, a DOE Office of Science User Facility under the same contract. Additional support for DESI was provided by the U.S. National Science Foundation (NSF), Division of Astronomical Sciences under Contract No. AST-0950945 to the NSF’s National Optical-Infrared Astronomy Research Laboratory; the Science and Technology Facilities Council of the United Kingdom; the Gordon and Betty Moore Foundation; the Heising-Simons Foundation; the French Alternative Energies and Atomic Energy Commission (CEA); the National Council of Humanities, Science and Technology of Mexico (CONAHCYT); the Ministry of Science and Innovation of Spain (MICINN), and by the DESI Member Institutions: www.desi.lbl.gov/collaborating-institutions. The DESI collaboration is honored to be permitted to conduct scientific research on I’oligam Du’ag (Kitt Peak), a mountain with particular significance to the Tohono O’odham Nation. Any opinions, findings, and conclusions or recommendations expressed in this material are those of the author(s) and do not necessarily reflect the views of the U.S. National Science Foundation, the U.S. Department of Energy, or any of the listed funding agencies.
\end{acknowledgements}

\bibliographystyle{bibtex/aa}
\bibliography{Bibliography}

\begin{appendix}
\onecolumn

\section{Sample selection}\label{app:sel}
\begin{figure*}[!h]
    \sidecaption
    \includegraphics[width=12cm]{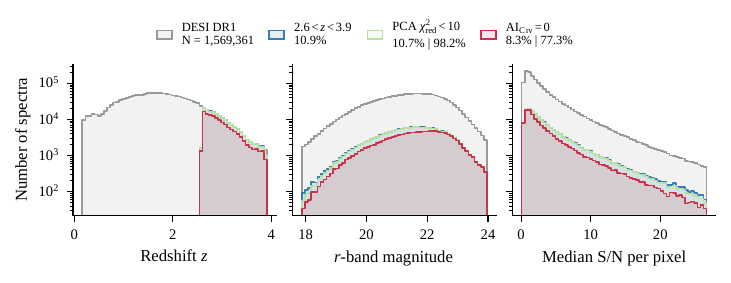}
    \caption{Distribution of redshift, ${r}$-band magnitudes, and median ${\mathrm{S}/\mathrm{N}}$ per pixel for the full DESI DR1 sample (gray) and successive selections. We report in the legend the counts for the full sample, the fraction of the full sample left after a selection, and the retained fraction from the previous selection.}
    \label{fig:seldist}
\end{figure*}

Figure~\ref{fig:seldist} shows the distribution of redshift, ${r}$-band magnitudes, and median ${\mathrm{S}/\mathrm{N}}$ per pixel for the full DESI DR1 sample and successive selections.
\FloatBarrier

\section{Confusion matrices}\label{app:cm}

Three classes are added to the matrices to better expose the various cases that can occur in the classification stage: fake, missing, and not-classified lines. Fake lines are those where the NN algorithm used for line identification tags noise as an absorption line. At the classification stage, these lines are expected to corrupt the algorithm's performance. Missing lines are, instead, absorption features that the line detection misses, and hence are not seen by \texttt{PILOT}. Finally, not-classified lines are not associated with any known class at the end of the procedure.

\begin{figure*}[!h]
    \centering
    \includegraphics[
        width=\textwidth,
        height=.9\textheight,
        keepaspectratio
    ]{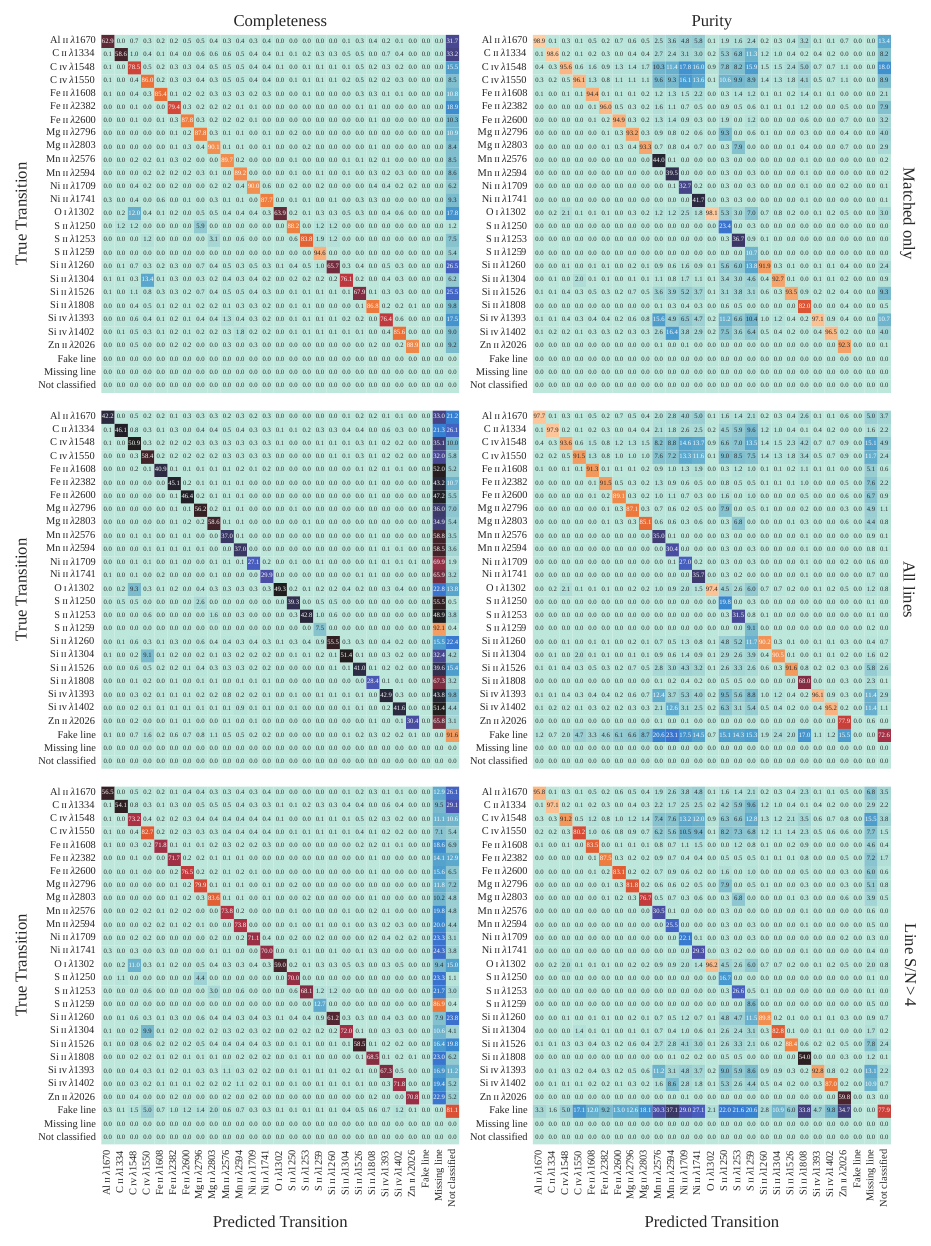}
    \caption{Confusion matrices for the transition classification. The left column is normalized along the true label axis, showing the total completeness along the main diagonal. The right column is normalized along the predicted label axis, showing the total purity along the main diagonal. The first row shows the case where a match is found, a true line corresponding to a detected line, including blended lines. The second row is the complete case, including fake lines (noise detected as absorption by the detection NN) and missing lines (true lines missed by the detection NN). The third row is the case where only lines with ${\mathrm{S}/\mathrm{N} > 4}$ are included in the counting.}\label{fig:cm}
\end{figure*}

The matrices in the left column are normalized along the true label rows, and along the main diagonal, it is possible to read the total completeness per class.
The matrices in the right column are instead normalized along the predicted label columns, and along the main diagonal, the total purity per class can be read.
Figure~\ref{fig:cm} presents three rows of panels to cover three different cases.
The first row takes into account only true lines with a matched predicted line.
This case shows that the main lines (\ion{C}{iv}, \ion{Fe}{ii}, \ion{Mg}{ii}, and \ion{Si}{iv}) have completeness (measures how well all members of a given true class are assigned to the same predicted group) around ${80\%}$ and purity (measures how clean each predicted group is with respect to the true labels) higher than ${90\%}$. 
Despite the small fraction of these lines that are misclassified, this has a significant impact on the purity of less common lines due to the substantial imbalance in the data.
The second row takes into account the full sample of lines.
The completeness here is dominated by the performance of the line detection NN \citep{mangola2026unet}, which reaches a completeness of ${90\%}$ at ${\mathrm{S}/\mathrm{N}_\mathrm{line} \sim 3.9}$. However, the number of lines in the range ${0 < \mathrm{S}/\mathrm{N}_\mathrm{line} \leq 4}$ is much higher than the number of lines at ${\mathrm{S}/\mathrm{N}_\mathrm{line} > 4}$.
Finally, the third row takes into account the subsample of true lines with ${\mathrm{S}/\mathrm{N}_\mathrm{line} > 4}$. In this case, the completeness rises again to around ${70\%}$ for most of the lines.
The purity is not significantly affected by the different cases, leading to the conclusion that the current performance bottleneck is due to the line detection more than to \texttt{PILOT}.
\FloatBarrier

\section{Completeness and purity of all the ions}\label{app:metrics}

\begin{figure*}[!h]
    \centering
    \resizebox{\hsize}{!}{\includegraphics{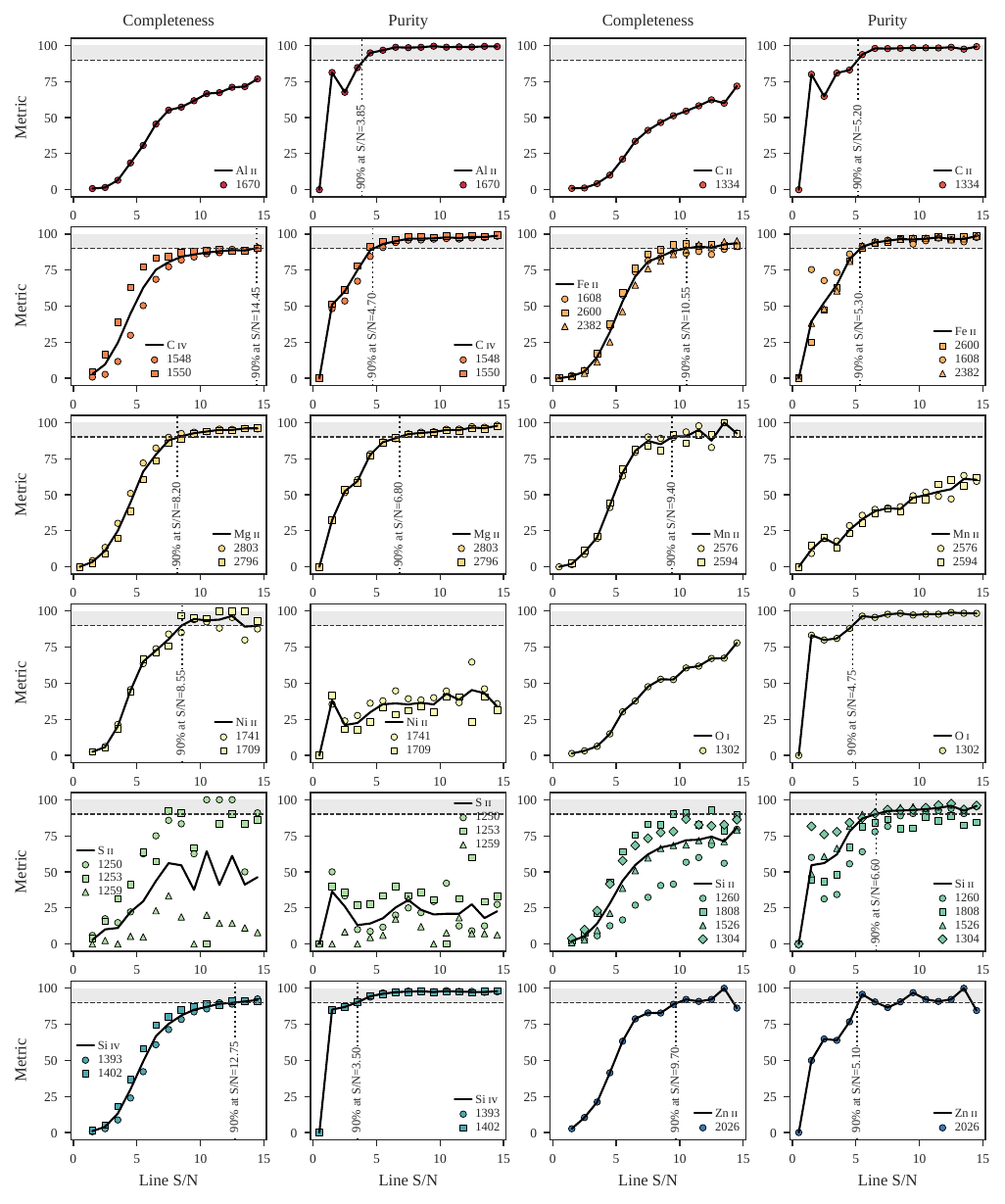}}
    \caption{Same as Fig.~\ref{fig:metrics}, for all the ions.}\label{fig:metrics_all}
\end{figure*}

Figure~\ref{fig:metrics_all} shows the completeness and purity as a function of ${\mathrm{S}/\mathrm{N}_\mathrm{line}}$ for all the ions in the mock spectra.
\FloatBarrier

\section{Continuum fit reliability}\label{app:cont}

\begin{figure*}[!h]
    \centering
    \includegraphics[
        width=\textwidth,
    ]{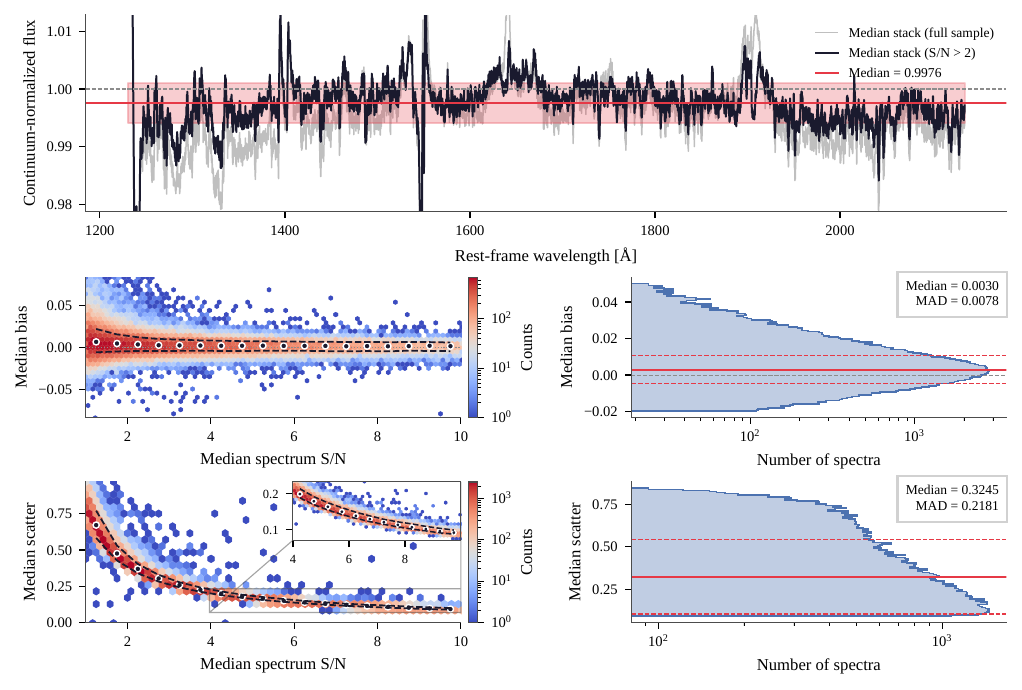}
    \caption{Checks on the continuum fitting reliability. Upper panel: stack of the continuum-normalized spectra. Only pixels with ${95\%}$ sample coverage are stacked to avoid edge effects. The median flux (gray for the full sample and black for the ${\mathrm{S}/\mathrm{N}_\mathrm{spec}>2}$ sample) is shown as a solid red line, and the shaded area shows the 16th--84th percentile range. Mid-left panel: relationship between median bias and spectrum ${\mathrm{S}/\mathrm{N}}$. The hexbin histogram shows the source distribution. The mean bias values in ${\mathrm{S}/\mathrm{N}}$ bins (${0.5}$ bin width) are reported as black points with their 16th--84th percentile ranges in dashed black lines. Mid-right panel: histogram of median bias per spectrum. The median bias of the sample is reported in the solid red line, and the ${\pm\ {\rm MAD}}$ range is in dashed red lines. Bottom-left panel: relationship between median scatter and spectrum ${\mathrm{S}/\mathrm{N}}$. The hexbin histogram shows the source distribution. The mean scatter values in ${\mathrm{S}/\mathrm{N}}$ bins (${0.5}$ bin width) are reported as black points with their 16th--84th percentile ranges in dashed black lines. Bottom-right panel: histogram of median scatter per spectrum. The median scatter of the sample is reported in the solid red line, and the ${\pm\ {\rm MAD}}$ range is in dashed red lines.}\label{fig:cont}
\end{figure*}

To evaluate the reliability of the continuum fitting model, we checked the stacked (median value per pixel along the spectra) continuum-normalized spectrum (Fig.~\ref{fig:cont}, upper panel) as a function of the quasar rest-frame wavelength for the fine-tuned model. Since the absorption lines are randomly distributed on each spectrum (no absorption features masks applied), stacking a large number of spectra will average them out, with a final stacked value of ${1}$. To limit edge effects while stacking spectra in the quasar rest frame, we restricted the stack to pixels with at least ${95\%}$ sample coverage. Peaks can be found in correspondence with the emission lines. These peaks are due to the PCA-continua model underestimating the continua within emission lines themselves. Finally, we checked for a relation with the median pixel ${\mathrm{S}/\mathrm{N}}$ per spectrum. The bias is distributed almost symmetrically around zero with the ${\mathrm{S}/\mathrm{N}}$ per spectrum. The median bias of the sample is ${0.3\%}$ but remains dominated by low-${\mathrm{S}/\mathrm{N}_\mathrm{spec}}$ spectra. The scatter decreases with the median pixel ${\mathrm{S}/\mathrm{N}}$ per spectrum. The median scatter of the sample is ${0.32}$ but is dominated by low-${\mathrm{S}/\mathrm{N}_\mathrm{spec}}$ spectra; the distribution peak is at a median scatter lower than ${0.15}$.
\FloatBarrier

\newpage
\section{Examples of classifications}\label{app:exmplDESI}

\begin{figure*}[!h]
    \centering
    \includegraphics[
        width=\textwidth,
    ]{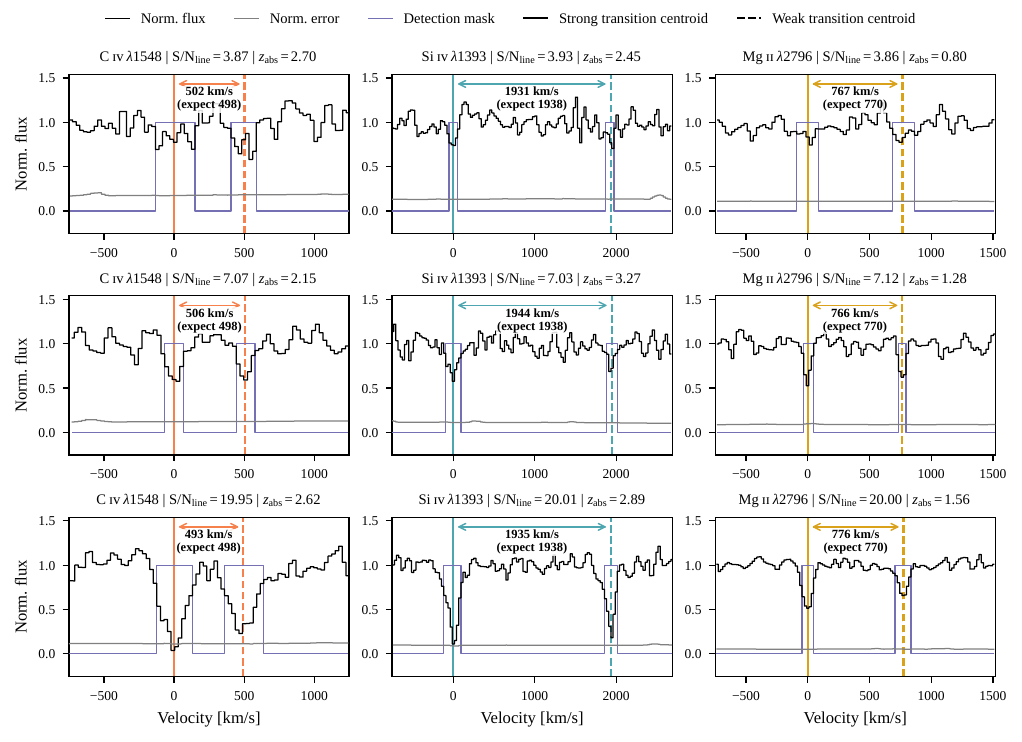}
    \caption{Examples of the pipeline applied to DESI DR1 spectra. Different ${\mathrm{S}/\mathrm{N}_\mathrm{line}}$ of the strong lines of the doublets are reported in the different rows. Different metals are reported in the different columns: \ion{C}{iv} in the left column, \ion{Si}{iv} in the middle column, and \ion{Mg}{ii} in the right column. The normalized flux is in black, the normalized error in gray, the binary mask of the detection model \citep{mangola2026unet} in purple, and the estimated centroids of the lines are reported as vertical lines (solid for the strong transition and dashed for the weak transition), color-coded by the metal labels. Finally, the measured and expected distances are reported in each panel.}\label{fig:exmplDESI}
\end{figure*}

Figure~\ref{fig:exmplDESI} reports different examples of the application of the full pipeline to the DESI DR1 spectra. We choose, for simplicity of visualization, to report only \ion{C}{iv}, \ion{Si}{iv}, and \ion{Mg}{ii} doublets as examples at different ${\mathrm{S}/\mathrm{N}_\mathrm{line}}$ levels. It is noticeable that the lower the ${\mathrm{S}/\mathrm{N}_\mathrm{line}}$, the less confident the classification is.
\FloatBarrier

\section{Comparison with \citet{anand2025civ}: both samples}\label{app:fow_anand}

\begin{figure*}[!h]
    \centering
    \resizebox{\hsize}{!}{\includegraphics{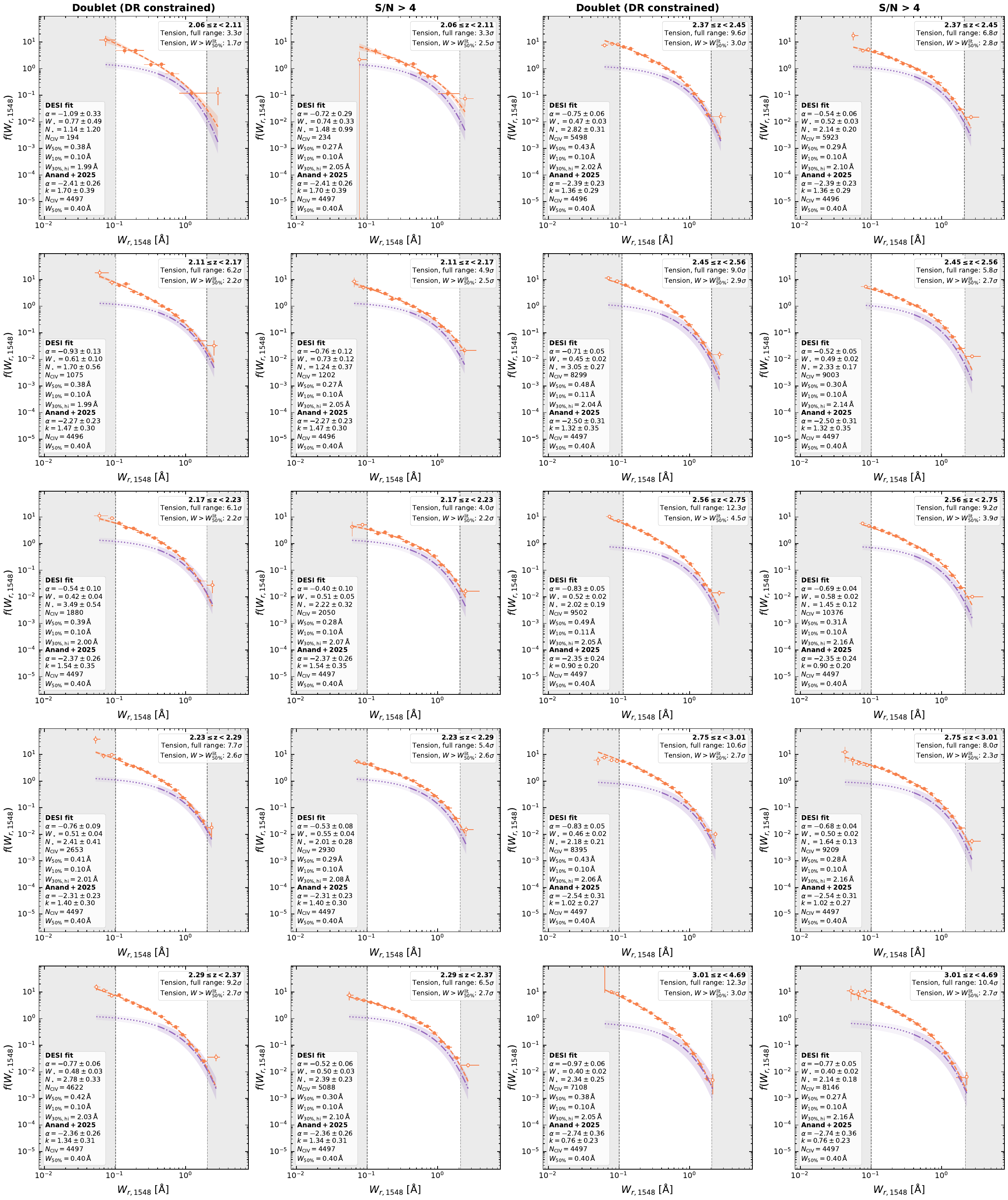}}
    \caption{Equivalent width frequency distributions for different redshift bins for the \ion{C}{iv}${\lambda 1548}$ line (orange dots), its fit (red dashed line), and comparison with \cite{anand2025civ} (purple dot-dashed line) for the doublet-constrained (odd columns) and ${\mathrm{S}/\mathrm{N}_\mathrm{line}>4}$ (even columns) samples. The shaded areas are the fit confidence intervals (${1\,\sigma}$). The vertical dashed black lines mark the fitted EW range, from the EW at which the completeness reaches ${10\%}$ to the EW above the completeness peak at which it drops below ${30\%}$; the points in the shaded gray areas (open symbols) are outside it. The dotted line and the light shaded area are the extrapolation at low-EW of the fit done by \cite{anand2025civ}. The tension is computed over the full EW range of the binned points and for the range ${W_\mathrm{r} \geq W_{\mathrm{r},50\%}^\mathrm{lit}}$.}\label{fig:fow_anand_all}
\end{figure*}

Figure~\ref{fig:fow_anand_all} shows the comparison with \cite{anand2025civ} for both the doublet-constrained and the ${\mathrm{S}/\mathrm{N}_\mathrm{line}>4}$ samples.
\FloatBarrier

\end{appendix}

\end{document}